\documentclass[a4paper,11pt]{article}
\usepackage{tikz}
\usepackage[numbers,sort&compress]{natbib}
\usepackage{jheppub}
\usepackage{booktabs}
\usepackage{tabularx}
\usepackage{array}
\usepackage{comment}
\usepackage[utf8]{inputenc}
\usepackage[title, titletoc]{appendix}

\makeatletter
\def\@fpheader{Prepared for submission to JHEP}
\makeatother

\preprint{KEK-TH-2902, KEK-Cosmo-0441}

\title{\boldmath Nonlinear Holst Gravity with Quadratic Torsion Invariants: Scalar–Tensor Equivalence, Physical Branches, and Fermionic Interactions} 

\author[1]{Jimin Wang,}
\author[2,3]{Taishi~Katsuragawa,}
\author[1]{Shinya Matsuzaki,}
\author[4,5]{Shin'ichi Nojiri}

\affiliation[1]{Center for Theoretical Physics and College of Physics, Jilin University, Changchun, 130012, China}
\affiliation[2]{Institute of Astrophysics, Central China Normal University, Wuhan 430079, China}
\affiliation[3]{Laboratory for Compact Object Astrophysics and Astronomical Technology, Central China Normal University, Wuhan 430079, China}
\affiliation[4]{KEK Theory Center, Institute of Particle and Nuclear Studies, 
High Energy Accelerator Research Organization (KEK), Oho 1-1, Tsukuba, Ibaraki 305-0801, Japan}
\affiliation[5]{
Kobayashi-Maskawa Institute for the Origin of Particles and the Universe, 
Nagoya University, Nagoya 464-8602, Japan
}

\emailAdd{jmwang25@mails.jlu.edu.cn}
\emailAdd{taishi@ccnu.edu.cn}
\emailAdd{synya@jlu.edu.cn}
\emailAdd{nojiri@nagoya-u.jp}

\abstract{
We investigate Einstein–Cartan gravity with a functional of Holst curvature and three independent parity-even quadratic torsion invariants. 
Eliminating torsion on regular branches in the defined model parameter space yields an effective pseudo-scalar whose kinetic structure, field domain, and induced Dirac-fermion interactions are controlled by the quadratic torsion parameters. 
We classify the physical scalar branches and derive the effective fermionic interactions and coupled field equations. For a quadratic Holst model, we obtain three distinct cosmological potentials. 
The globally ghost-free branch gives a hyperbolic potential that supports slow-roll evolution but is insufficient to provide a viable inflationary scenario. 
A second branch yields a trigonometric-type potential restricted only to a finite field domain without periodicity, which can realize conventional natural inflation. 
We also observe that toward the domain boundaries, fermionic couplings to the pseudo-scalar can be drastically enhanced. 
A third branch produces a quintessential-exponential potential admitting accelerating scalar-dominated solutions. 
Thus, the quadratic torsion parameters connect the pseudo-scalar dynamics and its interactions with matter to various cosmological scenarios.
} 


\begin{document}
\maketitle

\section{Introduction}

The Einstein–Cartan gravity extends general relativity (GR) by allowing a metric-compatible connection with nonzero torsion. 
Conventionally, the torsion is algebraically related to the spin density of matter, and in terms of Poincar\'e gauge theory, curvature and torsion are the field strengths associated with local Lorentz transformations and translations, respectively. 
This motivates the inclusion of additional curvature and torsion invariants in the gravitational action. 
Among possible invariants, the Holst curvature $\tilde R\equiv \epsilon^{\mu\nu\rho\sigma}R_{\mu\nu\rho\sigma}$ is of particular interest.
The Holst curvature is a parity-odd invariant that vanishes in torsion-free spacetime but becomes nontrivial in the presence of torsion~\cite{Holst:1995pc, Nieh:1981ww, Baekler:2011jt}. 
Moreover, it is also possible to consider a functional of the Holst curvature, $f(\tilde R)$, in analogy to the well-known $F(R)$ gravity as a nonlinear extension of GR~\cite{Nojiri:2017ncd, Nojiri:2010wj}.
The inclusion of such a nonlinear function of the Holst curvature leads to additional dynamics of the torsion sector, and this new field degree of freedom can be described by an effective pseudo-scalar field $\varphi$, while it is a pure scalar field in $F(R)$ gravity.

The inclusion of the Holst curvature not only modifies the gravity sector but also influences the matter sector.
For the matter sector, effective four-fermion interactions are generated by eliminating torsion if Dirac fermions are further included~\cite{Nieh:2017ijh, Shapiro:2001rz}.
The Holst curvature, therefore, modifies the torsion equations and affects the induced fermionic interactions~\cite{Perez:2005pm, Freidel:2005sn, Mercuri:2006um}.
Taveras et al.~\cite{Taveras:2008yf} and Torres-Gomez et al.~\cite{Torres-Gomez:2008hac} studied the dynamics of the Barbero–Immirzi field and its couplings to fermions, while Pradisi and Salvio~\cite{Pradisi:2022nmh} considered a broader class of metric-affine theories and derived the effective interactions involving a dynamical Holst pseudo-scalar and the matter fields.
More recently, Inagaki and Yoshioka~\cite{Inagaki:2024ltt} studied the Einstein–Cartan theory with a modified Holst term and nonminimal fermion couplings, and investigated fermion production in the early universe.
Thus, the Holst curvature potentially introduces new physics from the perspective of particle-physics phenomenology.

Earlier works have examined different aspects of Holst modified gravity, including the stability of quadratic Poincar\'e gauge theories~\cite{BeltranJimenez:2019hrm}, torsion-induced fermionic interactions~\cite{Freidel:2005sn, Pradisi:2022nmh, Inagaki:2024ltt}, and pseudo-scalar inflation~\cite{DiMarco:2023ncs}. 
These results would urge us to make a unified treatment of the scalar dynamics, matter interactions, and cosmological evolution. 
In this work, in the framework of modified Einstein-Cartan-Holst gravity, we focus on the additional parity-even quadratic invariants constructed from the irreducible component of torsion, and discuss the effect on the dynamics and physical properties of the pseudo-scalar induced by a functional of the Holst curvature.

We propose and investigate a gravitational action including an even function of the Holst curvature and the three parity-even quadratic invariants.
Introducing a Legendre pseudo-scalar and eliminating torsion, we show the effective description as a scalar–tensor theory and identify its regular physical branches. 
We then include minimally and nonminimally coupled Dirac fermions and derive the induced interactions and field equations, and find that the scalar kinetic structure and effective fermionic couplings are governed by the quadratic torsion parameters.
To investigate the cosmological consequences, we consider a quadratic Holst function as a benchmark model, $f(\tilde{R}) \propto \tilde{R}^2$. 
We find that different regular branches produce hyperbolic, trigonometric, and quintessential-exponential potentials, leading to distinct inflationary and late-time cosmological behaviors: 
The hyperbolic potential admits slow-roll evolution but is constrained by its predicted primordial perturbations. 
We also clarify that although the trigonometric potential provides a hilltop-like regime within a finite field domain, it lacks the periodicity because of a shift symmetry not reflected by the Legendre transformation and the existence of the domain boundaries: the pseudo-scalar does not act like a conventional axion-like particle (ALP).  
The quintessential-exponential potential admits accelerating scalar-dominated solutions relevant to dynamical dark energy (DE). 

This paper is organized as follows. 
Section~\ref{section_2} develops the scalar–tensor formulation, and Section~\ref{section_3} classifies the regular scalar branches. 
Sections~\ref{section_4} and \ref{section_5} derive the effective fermionic interactions and field equations. 
Section~\ref{section_6} examines the cosmological implications of the quadratic Holst model, followed by the summary of this paper and the related outlook in Section~\ref{section_7}.

\section{Geometric framework and scalar–tensor formulation}
\label{section_2}

\subsection{Definitions}

We summarize notations and definitions of the geometrical quantities.
In the Einstein-Cartan formalism, where we introduce a metric-compatible metric-affine theory with non-vanishing torsion, the tetrad $e^a{}_\mu$ and the Lorentz spin connection $\omega_\mu{}^{ab}=-\omega_\mu{}^{ba}$ are treated as independent variables. 
The tetrad defines the spacetime metric through the relation
\begin{align}
    g_{\mu\nu}=\eta_{ab}e^a{}_\mu e^b{}_\nu
\end{align}
with
$\eta_{ab}=\operatorname{diag}(-1,+1,+1,+1)$.

We impose metric compatibility as
\begin{align}
    \nabla_\rho g_{\mu\nu} 
    \equiv
    \partial_\rho g_{\mu\nu} 
    - \Gamma^\sigma{}_{\rho\mu} g_{\sigma\nu}
    - \Gamma^\sigma{}_{\rho\nu} g_{\mu\sigma}
    =0
    \,.
\end{align}
By the tetrad hypothesis, which is the compatibility condition between the spacetime and the local Lorentz covariant derivative, the following two definitions are equal,
\begin{align}
    D_\mu V^a
    &=
    \partial_\mu V^a
    +\omega_{\mu\,\,b}^{\,\,a} V^b\,,
    \\[1mm]
    e^a{}_\nu \nabla_\mu V^\nu
    &=
    e^a{}_\nu \left(
    \partial_\mu V^\nu
    +\Gamma^\nu{}_{\mu\sigma}V^\sigma\right)
    \,.
\end{align}
Here $D_\mu$ and $\nabla_\mu$ represent the local Lorentz and spacetime covariant derivatives, respectively. 
As a result, the affine connection is determined by the spin connection
\begin{align}
    \Gamma^\rho{}_{\mu\nu}
    =
    e_a{}^\rho
    \left(
    \partial_\mu e^a{}_\nu
    +\omega_\mu{}^a{}_b e^b{}_\nu
    \right)
    \,.
\end{align}
The torsion tensor is defined by the antisymmetric part of the affine connection
\begin{align}
    T^\rho{}_{\mu\nu}
    \equiv
    \Gamma^\rho{}_{\mu\nu}
    -\Gamma^\rho{}_{\nu\mu}
    \,.
\end{align}
The Lorentz field strength, or the Lorentz curvature, is defined as
\begin{align}
    R_{\mu\nu}{}^{ab}(\omega)
    \equiv
    2\,\partial_{[\mu}\,\omega_{\nu]}{}^{ab}
    +2\,\omega_{[\mu}{}^a{}_c\,
    \omega_{\nu]}{}^{cb}
    \,.
\end{align}
The spacetime curvature is related to the Lorentz curvature by 
$R^\rho{}_{\sigma\mu\nu}
=
e_a{}^\rho e_{\sigma b}R_{\mu\nu}{}^{ab}(\omega)\,.$

In four dimensions, torsion has in total 24 components and can be decomposed into three irreducible parts under the Lorentz group: a trace vector $T_\mu$, an axial vector $S_\mu$, and a tensor component $q^\rho{}_{\mu\nu}$. We denote
\begin{align}
    T_\mu
    \equiv
    T^\nu{}_{\mu\nu}
    \,, \quad
    S^\mu
    \equiv
    \epsilon^{\mu\nu\rho\sigma} T_{\nu\rho\sigma}
    \,,
\end{align}
where $\epsilon^{\mu\nu\rho\sigma}$ is the Levi-Civita tensor, with the convention $\epsilon^{0123}
=1/\sqrt{-g}\,$. The torsion tensor can then be decomposed into
\begin{align}
    T^\rho{}_{\mu\nu}
    =
    \frac{1}{3} 
    \left(
        \delta^\rho_\nu \, T_\mu
        - \delta^\rho_\mu \, T_\nu
    \right)
    +\frac{1}{6} \epsilon^\rho{}_{\mu\nu\lambda} \,S^\lambda
    + q^\rho{}_{\mu\nu}
    \,.
\label{irreducible_decomposition}
\end{align}
In particular, the trace and axial part of the tensor component vanish:
\begin{align}
    q^\nu{}_{\mu\nu}
    =0
    \,, \quad
    \epsilon^{\mu\nu\rho\sigma}q_{\nu\rho\sigma}
    =0
    \,.
\label{tensor_component_relation}
\end{align}
We then write the Ricci scalar $R$ and the Holst pseudo-scalar $\tilde R$ in terms of the irreducible torsion components as
\begin{align}
\begin{aligned}
    R
    &\equiv
    g^{\mu\nu}R^\rho{}_{\mu\rho\nu}
    \\
    &=
    \hat{R}
    +2\hat{\nabla}_\mu T^\mu
    -\frac{2}{3} T_\mu T^\mu
    +\frac{1}{24}S_\mu S^\mu
    +\frac{1}{2} q_{\mu\nu\rho}q^{\mu\nu\rho}
    \,,
\end{aligned}
\label{Ricci_scalar_decomposition}
\end{align}
and
\begin{align}
\begin{aligned}
    \tilde{R}
    &\equiv
    \epsilon^{\mu\nu\rho\sigma}R_{\mu\nu\rho\sigma}
    \\
    &=
    -\hat\nabla_\mu S^\mu
    +\frac{2}{3} S_\mu T^\mu
    +\frac{1}{2}
    \epsilon_{\alpha\beta\mu\nu}\,
    q_\lambda{}^{\alpha\beta}
    q^{\lambda\mu\nu}
    \,.
\end{aligned}
\label{Holst_scalar_decomposition}
\end{align}
The derivation of these curvature decompositions is given in Appendix~\ref{Appendix A}.
Here and below, a hat denotes the quantities constructed from the Levi-Civita connection.

\subsection{Scalar–tensor formulation}

We consider the following gravitational action:
\begin{align}
    S
    =
    \int d^4x\,e 
    \left[
        \frac{R}{2\kappa^2}
        +f(\tilde R)
        +\alpha S_\mu S^\mu
        +\beta T_\mu T^\mu
        +\gamma q_{\mu\nu\rho}q^{\mu\nu\rho}
    \right]
    \,,
\label{Eq: grav action}
\end{align}
where $e=\sqrt{-g}$ and $\kappa^2=8\pi G$.
$f(\tilde R)$ is a general function of the Holst curvature, while $\alpha$, $\beta$, and $\gamma$ are mass-dimension-two coefficients for the three quadratic invariants. 
The last three terms form the complete parity-even torsion-quadratic basis in Riemann--Cartan geometry~\cite{BeltranJimenez:2019hrm, Shapiro:2001rz, Karananas:2021zkl, Baekler:2010fr}. 
Since the parity invariance is imposed, $f(\tilde R)$ is, hereafter, assumed to be an even function, and the Legendre field introduced below transforms as a pseudo-scalar.

We introduce an auxiliary field $\chi$ by the Legendre transformation
\begin{align}
    f(\tilde R)
    \rightarrow 
    f(\chi)
    + f'(\chi)(\tilde R-\chi)
    \,.
\label{eq:auxiliary}
\end{align}
Variation with respect to $\chi$ gives $f''(\chi)(\tilde R-\chi)=0\,$. 
On a regular branch with $f''(\chi)\neq0\,$, this equation gives the solution $\chi=\tilde R\,$, and the Legendre map is locally invertible.
We define the Legendre field $\varphi$ and the potential $U(\varphi)$ as follows:
\begin{align}
    \varphi &\equiv f'(\chi)
    \, , \quad
    U(\varphi)
    \equiv \varphi \cdot \chi(\varphi)
    - f\bigl(\chi(\varphi)\bigr)
    \,.
\end{align}
The action~\ref{Eq: grav action} then becomes
\begin{align}
    S
    =\int d^4x\,e
    \left[
    \frac{R}{2\kappa^2}
    +\varphi\tilde R
    -U(\varphi)
    +\alpha S^2+\beta T^2+\gamma q^2
    \right]
    \, .
\label{scalar_tensor_action}
\end{align}
The Legendre potential satisfies the following relations:
\begin{align}
    U_\varphi
    &\equiv
    \frac{\partial U}{\partial \varphi}
    =
    \chi(\varphi)
    \,, \quad
    U_{\varphi\varphi}
    =
    \frac{1}{f''(\chi(\varphi))}
    \,.
\end{align}
Using Eqs.~\eqref{Ricci_scalar_decomposition} and \eqref{Holst_scalar_decomposition} and eliminating the boundary terms, the action~\ref{scalar_tensor_action} is further written as 
\begin{align}
    S=
    \int d^4x\,e\Bigg[
    \frac{\hat R}{2\kappa^2}
    -U(\varphi)
    +aS_\mu S^\mu
    +bT_\mu T^\mu
    +\frac{2\varphi}{3}S_\mu T^\mu
    +S^\mu\partial_\mu\varphi
    +\mathcal L_q
    \Bigg]
    \,.
\label{bulk_action}
\end{align}
where
$a \equiv \alpha +1/(48\kappa^2)$, $b \equiv \beta -1/(3\kappa^2)$, and $c \equiv \gamma +1/(4\kappa^2)$,
which are redefined coefficients. 
The tensor-component contribution $\mathcal{L}_{q}$ is given as
\begin{align}
    \mathcal{L}_{q}
    =
    c\,q_{\mu\nu\rho}q^{\mu\nu\rho}
    +\frac{\varphi}{2}
    \epsilon_{\alpha\beta\mu\nu}
    q_\lambda{}^{\alpha\beta}
    q^{\lambda\mu\nu}
    \,,
\end{align}
and its field equation is written as $(c+\varphi\star)q=0$, where $\star$ denotes the Hodge dual acting on the antisymmetric index pair of $q_{\mu\nu\rho}$. 
Since $\star^2=-1$, this equation has the unique solution $q_{\mu\nu\rho}=0$ for $c^2+\varphi^2\neq0$. 
We restrict the following analysis to this nondegenerate tensor-component sector.

Variation of Eq.~\eqref{bulk_action} with respect to $S_\mu$ and $T_\mu$ gives the algebraic field equations
\begin{align}
    2aS_\mu
    +\frac{2\varphi}{3}T_\mu
    +\partial_\mu\varphi
    &=0
    \,, \\
    2bT_\mu
    +\frac{2\varphi}{3}S_\mu
    &=0
    \,,
\end{align}
which can be put in matrix form,
\begin{align}
    2
    \begin{pmatrix}
    a&\varphi/3\\
    \varphi/3&b
    \end{pmatrix}
    \begin{pmatrix}
    S_\mu\\
    T_\mu
    \end{pmatrix}
    =
    -\begin{pmatrix}
    \partial_\mu\varphi\\
    0
    \end{pmatrix}
    \,.
\label{trace_axial_equation}
\end{align}
We denote the determinant of the coefficient matrix as
\begin{align}
    D(\varphi)
    \equiv
    ab-\frac{\varphi^2}{9}
    \,.
\label{degenerate_condition}
\end{align}
For $D(\varphi) \neq 0$, the matrix is invertible, and the torsion fields can be uniquely solved as
\begin{align}
    S_\mu
    &=
    -\frac{b}{2D(\varphi)}
    \partial_\mu\varphi
    \,, \\
    T_\mu
    &=
    \frac{\varphi}{6D(\varphi)}
    \partial_\mu\varphi
    \,.
\end{align}
Substituting these solutions into the trace–axial Lagrangian gives the on-shell Lagrangian
\begin{align}
    \mathcal L_{ST}^{\mathrm{on-shell}}
    =
    -\frac{b}{4D(\varphi)}
    \partial_\mu\varphi \,\partial^\mu\varphi\,.
\end{align}
The regular scalar–tensor action is then
\begin{align}
    S_{\mathrm{eff}}
    =
    \int d^4x\,e
    \left[
        \frac{\hat R}{2\kappa^2}
        -\frac12K(\varphi)
        \partial_\mu\varphi\, \partial^\mu\varphi
        -U(\varphi)
    \right]
    \,,
\label{scalar-tensor_action}
\end{align}
with the kinetic function defined as
\begin{align}
    K(\varphi)
    \equiv
    \frac{b}
    {2\left(ab-\varphi^2/9\right)}
    \,.
\label{Kinetic_function}
\end{align}
The sign of $K(\varphi)$ determines whether the propagating scalar has a positive kinetic term. 
The pseudo-scalar dynamics follows from Eq.~\eqref{scalar-tensor_action}. In the absence of matter sources, its equation of motion is
\begin{align}
    K(\varphi)\hat\Box\varphi
    +\frac{1}{2} K_\varphi(\varphi)
    \partial_\mu\varphi\partial^\mu\varphi
    -U_\varphi(\varphi)
    =0
    \,.
\end{align}

Since the effective scalar Lagrangian is linear in $X\equiv-(1/2)(\partial\varphi)^2$, the kinetic function does not introduce nonlinear k-essence interactions. 
On a regular branch with $K(\varphi)>0$, the scalar can be canonically normalized.
Here by \textit{regular} we mean the coefficient matrix is nondegenerate. 
Furthermore, the regular scalar–tensor description requires both a locally invertible Legendre map ($f''(\chi) \neq 0$) and a nondegenerate torsion Hessian ($D(\varphi) \neq 0$, $c^2+\varphi^2\neq0$).

\section{Regularity and scalar dynamics}
\label{section_3}

We classify the scalar dynamics according to the regularity of the trace–axial equations \eqref{trace_axial_equation} and the sign of the kinetic function $K(\varphi)$.
The trace-axial Hessian is
\begin{align}
    \mathcal H_{AB}^{\mu\nu}
    =
    \frac{\partial^2\mathcal L_{ST}}
    {\partial Y_\mu^A\partial Y_\nu^B}
    \,,
\end{align}
with $Y_\mu^A\equiv(S_\mu,T_\mu)$.
By Eq.~\eqref{bulk_action} we obtain its explicit form and the determinant 
\begin{align}
    \mathcal H_{AB}^{\mu\nu}
    &=
    g^{\mu\nu} M_{ST}
    =
    2g^{\mu\nu}
    \begin{pmatrix}
        a&\varphi/3\\
        \varphi/3&b
    \end{pmatrix}
    \,, \\
    \det M_{ST}
    &=
    4\left(ab
    -\frac{\varphi^2}{9}\right)
    =
    4 D(\varphi)
    \,.
\end{align}
Since the metric is nondegenerate, the degenerate condition of the Hessian is $D(\varphi)=0\,.$
Degeneracy occurs at $\varphi=\pm3\sqrt{ab}$ for $ab>0$, or at $\varphi=0$ for $ab=0\,$. For $ab<0\,,$ the Hessian is nondegenerate throughout the real pseudo-scalar field domain.
On regular branches, the pseudo-scalar has positive kinetic energy if $K(\varphi)>0$, or equivalently $b/D(\varphi)>0$ by Eq.~\eqref{Kinetic_function}.
For $K(\varphi)<0$, the propagating pseudo-scalar is a ghost.
\footnote{Classically, the kinetic energy of this mode is unbounded below,
which can destabilize the system when the mode interacts with ordinary matter.
In canonical quantization, requiring positive excitation energies leads to
negative-norm states, incompatible with the usual probabilistic interpretation.
In gauge theories, free Faddeev--Popov ghosts have an energy spectrum
bounded below. Their one-particle states are absent from the physical
Becchi--Rouet--Stora--Tyutin (BRST) cohomology.}
Table~1 summarizes the classification for a nondegenerate trace--axial Hessian.

\begin{table}[htbp]
\centering
\label{tab:branch_classification}
\renewcommand{\arraystretch}{1.5}
\begin{tabular}{cccc}
    \toprule
    Parameters
    & Regular field domain
    & Sign of $K$
    & Scalar sector \\
    \midrule
    $a>0,\ b>0$
    & $|\varphi|<3\sqrt{ab}$
    & $+$
    & Positive kinetic energy \\

    $a>0,\ b>0$
    & $|\varphi|>3\sqrt{ab}$
    & $-$
    & Ghost \\

    $a<0,\ b<0$
    & $|\varphi|<3\sqrt{ab}$
    & $-$
    & Ghost \\

    $a<0,\ b<0$
    & $|\varphi|>3\sqrt{ab}$
    & $+$
    & Positive kinetic energy \\

    $a>0,\ b<0$
    & $\varphi\in\mathbb{R}$
    & $+$
    & Positive kinetic energy \\

    $a<0,\ b>0$
    & $\varphi\in\mathbb{R}$
    & $-$
    & Ghost \\

    $a=0,\ b<0$
    & $\varphi\neq 0$
    & $+$
    & Positive kinetic energy \\

    $a=0,\ b>0$
    & $\varphi\neq 0$
    & $-$
    & Ghost \\

    $b=0$
    & $\varphi\neq 0$
    & $0$
    & Nondynamical scalar \\
    \bottomrule
\end{tabular}
\caption{Classification of the regular branches according to
the sign of the kinetic function $K(\varphi)$\,.}
\end{table}

The quadratic torsion parameters determine the kinetic sign as well as the field configurations accessible to a healthy pseudo-scalar.
The branch $a>0\,,\ b<0$ has a positive kinetic term throughout the real $\varphi$ domain, including the Einstein–Cartan parameter choice $\alpha=\beta=0\,$. 
For $a>0\,,\ b>0\,$, the healthy scalar is restricted to $|\varphi|<3\sqrt{ab}\,$, while the regions beyond these boundaries contain a ghost. For $a<0\,,\ b<0\,$, the positive-kinetic regions lie outside this interval. The case $a=0\,,\ b<0$ has two regular domains $\varphi>0$ and $\varphi<0\,$. 
In the special case $b=0$ with $D(\varphi)\neq0\,$, the kinetic term vanishes, and the pseudo-scalar becomes nondynamical, with its value fixed algebraically by $U_\varphi=0\,$.

On a positive-kinetic branch, we introduce the canonical field $\theta$ by
\begin{align}
    \frac{d\theta}{d\varphi}
    =
    \sqrt{K(\varphi)}
    \,.
\label{canonicalization}
\end{align}
The canonical potential is denoted as $V(\theta)
\equiv U(\varphi(\theta))\,.$
At a stationary background $\varphi=\varphi_0\,$ with 
$U_\varphi(\varphi_0)=0\,,$
the canonical scalar mass squared is
\begin{align}
    m_\theta^2
    =
    \left.\frac{d^2V}{d\theta^2}\right|_{\theta_0}
    =
    \frac{U_{\varphi\varphi}(\varphi_0)}
    {K(\varphi_0)}
    =
    \frac{2D(\varphi_0)}
    {b f''(\chi(\varphi_0))}
    \,.
\label{scalar_mass}
\end{align}
A regular, ghost-free GR vacuum exists only in the $a>0\,,\ b<0$ and $a>0\,,\ b>0$ branches.

For the general parity-even function $f(\tilde R)\,$, the Legendre relation $U_\varphi=\chi$ together with $f'(0)=0$ implies that a constant-field vacuum must satisfy $\varphi_0=0\,$, assuming a locally invertible Legendre map. 
This configuration is regular and has a positive kinetic term when $D(0)=ab\neq0\,$, $K(0)=1/(2a)>0\,$, and $c\neq0\,$. 
In the absence of fermionic sources, torsion then vanishes, and the field equations reduce to those of GR with $\Lambda_{\mathrm{eff}}=\kappa^2U(0)=-\kappa^2f(0)\,$. 
The other ghost-free branches either exclude $\varphi=0$ or reach it only at a degenerate boundary. 
This GR vacuum is a background solution rather than a complete reduction to GR since the pseudoscalar remains dynamical.

\section{Effective fermionic interactions}
\label{section_4}

We now introduce a Dirac field in the Riemann--Cartan formulation before eliminating torsion. The minimally coupled Hermitian Dirac Lagrangian is
\begin{align}
    \mathcal L_{D}
    =
    \frac{i}{2}\left[
    \bar\psi\gamma^\mu D_\mu\psi
    -(D_\mu\bar\psi) \gamma^\mu\psi
    \right]
    -m\bar\psi\psi 
    \,.
\label{Dirac_Lagrangian}
\end{align}
We apply the conventions $\bar\psi=\psi^\dagger\gamma^0$ and $\gamma^5=i\gamma^0\gamma^1\gamma^2\gamma^3\,$. The spinor covariant derivatives are defined by
\begin{align}
\begin{aligned}
    D_\mu\psi
    &=
    \partial_\mu\psi
    -\frac{i}{2}\omega_{\mu ab}\mathcal J^{ab}\psi
    \,, \\
    D_\mu\bar\psi
    &=
    \partial_\mu\bar\psi
    +\frac{i}{2}\omega_{\mu ab}\bar\psi\mathcal J^{ab}
    \,,
\end{aligned}
\end{align}
where
\begin{align}
    \mathcal{J}^{ab}
    =
    -\frac{i}{4}[\gamma^a,\gamma^b]
    \, , \quad
    \{\gamma^a,\gamma^b\}
    =
    -2\eta^{ab}
    \,.
\end{align}
 
Decomposing the spin connection as $\omega_{\mu ab}=\hat\omega_{\mu ab}+K_{\mu ab}\,$, the minimally coupled Dirac Lagrangian becomes
\begin{align}
    \mathcal{L}_D
    =
    \frac{i}{2}\left[
    \bar\psi \gamma^\mu \hat D_\mu \psi
    - (\hat D_\mu \bar\psi) \gamma^\mu\psi
    \right]
    -m\bar\psi\psi
    - \frac{1}{8} S_\mu J^\mu_A
    \,,
\label{Dirac_Lagrangian_current}
\end{align}
where $J_A^\mu=\bar\psi\gamma^\mu\gamma^5\psi\,$. 
Thus, minimal Dirac coupling involves only the axial torsion component. 
The detailed derivation is given in Appendix~\ref{Appendix B}.

We also include a parity-even nonminimal coupling between the torsion trace and the vector current $J_V^\mu=\bar\psi\gamma^\mu\psi\,$. The torsion-dependent fermionic Lagrangian is then
\begin{align}
    \mathcal L_{\mathrm{fermion}}
    =
    -\frac18 S_\mu J_A^\mu
    +c_V T_\mu J_V^\mu
    \,.
\label{L_int}
\end{align}
where the axial coupling is fixed by the minimal Dirac action, while $c_V$ represents the independent nonminimal coupling. For multiple Dirac fermions, the axial coefficient retains the geometric value $-1/8\,$, while the nonminimal vector coupling may depend on the fermion species.

Including the contributions in Eq.~\eqref{L_int}, the trace–axial Lagrangian in Eq.~\eqref{bulk_action} becomes
\begin{align}
    \mathcal L_{ST}
    =
    aS_\mu S^\mu
    +bT_\mu T^\mu
    +\frac{2\varphi}{3} S_\mu T^\mu
    +S_\mu A^\mu
    +T_\mu V^\mu
    \,.
\label{L_ST}
\end{align}
where
\begin{align}
    A_\mu \equiv \partial_\mu\varphi-\frac18 J_{A\mu}
    \, , \quad
    V_\mu \equiv c_V J_{V\mu}
    \, .
\end{align}
Variation with respect to $S_\mu$ and $T_\mu$ gives the algebraic equations
\begin{align}
    2
    \begin{pmatrix}
        a&\varphi/3\\
        \varphi/3&b
    \end{pmatrix}
    \begin{pmatrix}
        S_\mu\\
        T_\mu
    \end{pmatrix}
    =
    -
    \begin{pmatrix}
        A_\mu\\
        V_\mu
    \end{pmatrix}
    \,.
\end{align}
For $D(\varphi)\neq0\,$, the solutions are
\begin{align}
    S_\mu
    =
    -\frac{b}{2D}A_\mu
    +\frac{\varphi}{6D} V_\mu
    \,, \\
    T_\mu
    =
    \frac{\varphi}{6D} A_\mu
    -\frac{a}{2D} V_\mu
    \,.
\end{align}
Since there is no source of the tensor component in Eq.~\eqref{L_ST}, the equation and solution for $q_{\mu\nu\rho}$ remain unchanged. 

Substituting the solutions into $\mathcal{L}_{\rm{ST}}$ gives the on-shell Lagrangian
\begin{align}
\begin{aligned}
    \mathcal L_{ST}^{\rm{on-shell}}
    =
    &-\frac{b}{4D}(\partial\varphi)^2
    +\frac{b}{16D}
    \partial_\mu \varphi J_A^\mu
    +\frac{\varphi c_V}{6D}
    \partial_\mu \varphi J_V^\mu
    \\
    &-\frac{b}{256D} J_A^2
    -\frac{ac_V^2}{4D} J_V^2
    -\frac{\varphi c_V}{48D}
    J_A J_V
    \,.
\end{aligned}
\label{LST_effective}
\end{align}
Together with the Einstein–Hilbert term, the Legendre potential, and the torsion-free Dirac Lagrangian, Eq.~\eqref{LST_effective} determines the effective scalar–fermion action on any regular branch. 

To see this more clearly,
we choose the branch $a>0\,,\ b<0\,$ as an example, where the scalar kinetic term is positive throughout the real $\varphi$ domain. Using the canonical field defined in Eq.~\eqref{canonicalization}, we obtain
\begin{align}
    D(\varphi)
    =
    ab\cosh^2v
    \,, \quad
    \frac{d\varphi}{d\theta}
    =
    \sqrt{2a}\cosh v
    \,,
\end{align}
where $v \equiv \sqrt2\theta/(3\sqrt{-b})$.
The canonical action is, therefore, 
\begin{align}
\begin{aligned}
    S_{\mathrm{eff}}
    =
    \int d^4x\,e &
    \bigg[
        \frac{\hat R}{2\kappa^2}
        -\frac12\partial_\mu\theta\partial^\mu\theta
        -V(\theta)
    \\
    &
        +\frac{i}{2}
        \left(
            \bar\psi \gamma^\mu \hat D_\mu \psi
            - \hat D_\mu \bar\psi \gamma^\mu\psi
        \right)
        -m\bar\psi\psi
    \\
    &
        +C_{\theta A}(\theta)\partial_\mu\theta J_A^\mu
        +C_{\theta V}(\theta)\partial_\mu\theta J_V^\mu
    \\
    &
        +C_{AA}(\theta)J_{A\mu}J_A^\mu
        +C_{VV}(\theta)J_{V\mu}J_V^\mu
        +C_{AV}(\theta)J_{A\mu}J_V^\mu
    \bigg]
    \,.
\end{aligned}
\label{canonical_action}
\end{align}
The coupling functions take the explicit forms
\begin{align}
\begin{aligned}
    C_{\theta A}(\theta)
    &=
    \frac{1}{8\sqrt{2a}} \operatorname{sech}v
    \,, \quad
    C_{\theta V}(\theta)
    =
    -\frac{c_V}{\sqrt{-2b}}\tanh v
    \,, \\
    C_{AA}(\theta)
    &=
    -\frac{1}{256a}\operatorname{sech}^2v
    \,, \quad
    C_{VV}(\theta)
    =
    -\frac{c_V^2}{4b}\operatorname{sech}^2v
    \,, \\
    C_{AV}(\theta)
    &=
    \frac{c_V}{16\sqrt{-ab}}
    \tanh v\,\operatorname{sech}v
    \,.
\end{aligned}
\label{couplings_explicit}
\end{align}
All five coupling functions are finite for $\theta\in\mathbb R$ on this branch.
Their field dependence leads to relations among the effective interactions. For example, using Eq.~\eqref{canonicalization} we obtain
\begin{align}
    C_{AA}(\theta)
    =
    -\frac12 C_{\theta A}^2(\theta)
    \,.   
\end{align}
Furthermore, parameter $a$ controls the axial interaction strengths, while parameter $b$ controls the vector-current interaction and the characteristic field scale $3\sqrt{-b/2}$ appearing in the coupling functions. The tensor-torsion parameter $c$ does not enter these interactions since $q_{\mu\nu\rho}$ has no fermionic source.

The two derivative couplings in Eq.~\eqref{canonical_action} have different physical properties. For the vector current, we can write
\begin{align}
    C_{\theta V}(\theta)\partial_\mu\theta J_V^\mu
    =
    \hat\nabla_\mu(F_V J_V^\mu)
    -F_V\hat\nabla_\mu J_V^\mu
    \,,   
\end{align}
where $F_V'(\theta)=C_{\theta V}(\theta)$. 
When the fermion number current is conserved, i.e., no fermion number violation, this interaction can be removed by a local phase redefinition of the fermion field and does not represent an independent physical coupling.
However, if the theory involves fermion number violation, e.g., baryon number/lepton number violation, this vector coupling becomes important when the pseudo-scalar rolls spatially homogeneously, which acts like 
a chemical potential operator.
We will come back to this point later in the Outlook  section~\ref{section_7}.

In contrast, the axial current is not conserved for massive Dirac fermions. At the classical level, it satisfies $\hat\nabla_\mu J_A^\mu=2im\bar\psi\gamma^5\psi$. Integrating the axial derivative coupling by parts then gives a pseudo-scalar mass interaction. Near $\theta=0\,$, its leading contribution is
\begin{align}
    \mathcal L_{\theta A}
    \simeq
    -2m C_{\theta A}(0)\,
    \theta\,\bar\psi i\gamma^5\psi
    \,,   
\end{align}
up to a total derivative. For massless fermions, the classical axial current is conserved, while quantum effects can generate anomalous contributions.

\section{Field equations}
\label{section_5}

The effective action in Eq.~\eqref{canonical_action} describes Einstein gravity coupled to a canonical pseudo-scalar and Dirac fermions. We derive the field equations by varying the action \eqref{canonical_action} with respect to the metric, the pseudo-scalar $\theta$, and the fermionic fields.

\subsection{Metric field equation}

Variation of the effective action with respect to the metric gives the Einstein equation
\begin{align}
    \hat G_{\mu\nu}
    =
    \kappa^2 T_{\mu\nu}^{\mathrm{eff}}
    \,,
\label{metric_field_equation}
\end{align}
where $\hat G_{\mu\nu}$ is the Einstein tensor. 
The effective energy–momentum tensor is defined by
\begin{align}
    T_{\mu\nu}^{\mathrm{eff}}
    \equiv
    -\frac{2}{\sqrt{-g}}
    \frac{\delta S_{\mathrm{matter}}}
    {\delta g^{\mu\nu}}
    \,,
\label{EM_tensor_definition}
\end{align}
with $S_{\mathrm{matter}}$ containing all terms in Eq.~\eqref{canonical_action} except the Einstein–Hilbert term. 
We decompose different matter contributions as
\begin{align}
    T_{\mu\nu}^{\mathrm{eff}}
    =
    T_{\mu\nu}^{(\theta)}
    +T_{\mu\nu}^{(D)}
    +T_{\mu\nu}^{(\mathrm{int}}
    \,,
\end{align}
where the pseudo-scalar contribution takes the standard form
\begin{align}
    T_{\mu\nu}^{(\theta)}
    =
    \partial_\mu\theta \partial_\nu\theta
    -g_{\mu\nu}
    \left[
        \frac12\partial_\rho\theta\partial^\rho\theta
        +V(\theta)
    \right]
    \,.
\label{scalar_energy_momentum_tensor}
\end{align}

The Dirac fermion contribution is obtained from the symmetric tetrad variation~\cite{Alcubierre:2025wgj} as
\begin{align}
\begin{aligned}
    T_{\mu\nu}^{(D)}
    =
    &-\frac{i}{2} 
    \left[
        \bar\psi\gamma_{(\mu}\hat D_{\nu)}\psi
        -(\hat D_{(\mu}\bar\psi) \gamma_{\nu)}\psi
    \right]
    \\
    &+g_{\mu\nu}
    \left[
        \frac{i}{2}
        \left(
            \bar\psi \gamma^\mu \hat D_\mu \psi
            - \hat D_\mu \bar\psi \gamma^\mu\psi
        \right)
        -m\bar\psi\psi
    \right]
    \,, 
\end{aligned}
\label{Dirac_energy_momentum_tensor}
\end{align}
and the parentheses here denote symmetrization with a factor of $1/2$.

Denoting the five interaction terms in Eq.~\eqref{canonical_action} by $\mathcal L_{\mathrm{int}}$, their contribution is
\begin{align}
    T_{\mu\nu}^{(\mathrm{int}}
    =
    g_{\mu\nu}\mathcal L_{\mathrm{int}}
    -C_{\theta A}(\theta)\partial_{(\mu}\theta J_{A\nu)}
    -C_{\theta V}(\theta)\partial_{(\mu}\theta J_{V\nu)}
    \,. 
\label{interaction_energy_momentum_tensor}
\end{align}
Details of the variation are given in Appendix~\ref{Appendix C}.

\subsection{Pseudo-scalar field equation}

Variation of the effective action with respect to $\theta$ yields the pseudo-scalar field equation
\begin{align}
\begin{aligned}
    \hat\Box\theta
    -V'(\theta)
    &=
    C_{\theta A}(\theta)\hat\nabla_\mu J_A^\mu
    +C_{\theta V}(\theta)\hat\nabla_\mu J_V^\mu
    \\
    & \quad
    -C_{AA}'(\theta)J_{A\mu}J_A^\mu
    -C_{VV}'(\theta)J_{V\mu}J_V^\mu
    -C_{AV}'(\theta)J_{A\mu}J_V^\mu
    \,,
\end{aligned}
\label{scalar_field_equation}
\end{align}
where $\hat\Box = \hat\nabla_\mu\hat\nabla^\mu$, and a prime denotes differentiation with respect to $\theta$. 

The fermionic sector affects the pseudo-scalar evolution through the divergence of the fermionic currents and the field dependence of the four-fermion couplings. 
Since the vector current is conserved for the Dirac field, its derivative coupling does not contribute to the scalar equation on shell. 
The axial current can provide a source for the pseudo-scalar, particularly for massive fermions.

\subsection{Dirac field equations} 

Variation of the effective action with respect to $\bar\psi$ gives the interacting Dirac equation
\begin{align}
\begin{aligned}
    0
    &=
    \left(i\gamma^\mu\hat D_\mu-m_\psi\right)\psi
    \\
    & \quad
    +\left[
        C_{\theta V}\partial_\mu\theta
        + 2C_{VV}J_{V\mu}
        + C_{AV}J_{A\mu}
    \right]
    \gamma^\mu\psi
    \\
    & \quad
    +\left[
        C_{\theta A}\partial_\mu\theta
        + 2C_{AA}J_{A\mu}
        + C_{AV}J_{V\mu}
    \right]
    \gamma^\mu\gamma^5\psi\,.
\end{aligned}    
\label{Dirac_field_equation}
\end{align}
Similarly, the equation for $\bar\psi$ is given by variation with respect to $\psi\,$.

The Dirac equation contains effective vector and axial-vector interactions determined by the pseudo-scalar gradient and the fermionic currents. Together, the scalar and fermion equations describe mutually coupled dynamics, with the interaction strengths fixed by the torsion parameters. The on-shell form of the effective energy–momentum tensor, obtained using the Dirac equations, is given in Appendix~\ref{Appendix C}.

In the original Riemann–Cartan formulation, the curvature satisfies the second Bianchi identity
\begin{align}
    D R^a{}_b=0
    \,,    
\end{align}
where $D$ is the exterior covariant derivative defined by the full spin connection. In spacetime components, this identity reads
\begin{align}
\begin{aligned}
    0
    &=
    \nabla_\lambda R^\rho{}_{\sigma\mu\nu}
    +\nabla_\mu R^\rho{}_{\sigma\nu\lambda}
    +\nabla_\nu R^\rho{}_{\sigma\lambda\mu}
    \\
    & \qquad
    +T^\tau{}_{\lambda\mu}R^\rho{}_{\sigma\tau\nu}
    +T^\tau{}_{\mu\nu}R^\rho{}_{\sigma\tau\lambda}
    +T^\tau{}_{\nu\lambda}R^\rho{}_{\sigma\tau\mu}
    \,.
\end{aligned}    
\end{align}
Unlike the torsion-free case, the corresponding contracted identities do not generally imply $\nabla_\mu G^{\mu\nu}=0\,$. Instead, the conservation of energy–momentum is related to the spin current and torsion through the Noether identities associated with diffeomorphism and local Lorentz invariance~\cite{Hehl:1976kj}.

To express these relations, let $\Theta^\mu{}_\nu$ and $s^\mu{}_{ab}$ denote the canonical energy–momentum and spin currents obtained by varying the original matter action with respect to the tetrad and spin connection, respectively. 
The identities on the matter equations of motion are then written as
\begin{align}
\begin{aligned}
    (\nabla_\mu+T_\mu)\Theta^\mu{}_\nu
    &=
    T^\lambda{}_{\nu\mu}\Theta^\mu{}_\lambda
    + \frac12 R^{ab}{}_{\nu\mu}s_{ab}{}^\mu
    \,, \\
    (\nabla_\mu+T_\mu)s^\mu{}_{ab}
    &=
    -2\Theta_{[ab]}
    \,,
\end{aligned}    
\end{align}
where \(T_\mu=T^\lambda{}_{\mu\lambda}\). These relations describe the coupling of energy–momentum and spin to the torsionful geometry.

In our framework, the torsion components can be eliminated algebraically on regular branches. Their effects are then encoded in the pseudoscalar kinetic function, scalar–fermion derivative couplings, and four-fermion interactions. The resulting effective action is expressed entirely in terms of the Levi–Civita connection, and its Einstein equation satisfies
\begin{align}
    \hat\nabla^\mu T_{\mu\nu}^{\mathrm{eff}}=0
    \,.    
\end{align}
Here $T_{\mu\nu}^{\mathrm{eff}}$ includes the pseudoscalar, Dirac, and induced interaction contributions. Thus, the effective conservation law incorporates the torsion-induced interactions while remaining consistent with the generalized Noether identities of the original Riemann–Cartan formulation.

The pseudo-scalar and fermionic sectors are not separately conserved because the energy and momentum can change through their effective interactions. In particular, the scalar contribution satisfies
\begin{align}
    \hat\nabla^\mu T_{\mu\nu}^{(\theta)}
    =
    \bigl[ \hat\Box\theta-V'(\theta)\bigr]
    \partial_\nu\theta
    \,,    
\end{align}
which is generally nonzero in the presence of fermionic sources, as shown by Eq.~\eqref{scalar_field_equation}.

\section{Cosmological implications}
\label{section_6}

To examine how the quadratic torsion parameters affect the canonical potential and its cosmological evolution, we consider the quadratic Holst model
\begin{align}
    f(\tilde R)
    =\frac{\lambda}{2}\tilde R^2
    \,, \quad 
    \lambda>0
    \,,
\end{align}
for which the Legendre potential is $U(\varphi)=\varphi^2/(2\lambda)$.

We consider a spatially flat FLRW background dominated by a homogeneous pseudo-scalar $\theta(t)\,$, neglecting the fermionic contribution to the background dynamics. The scalar–tensor action then gives the Friedmann equations as
\begin{align}
    3H^2
    &=
    \kappa^2\left(\frac12\dot\theta^2+V(\theta)\right)
    \,, \\
    0
    &=
    \ddot\theta+3H\dot\theta+V'(\theta)
    \,,
\end{align}    
where $H$ is the Hubble parameter. The cosmological behavior depends on the canonical potential $V(\theta)\,$, which takes different forms on the regular branches of the theory.

\subsection{Hyperbolic potential and slow-roll dynamics (\texorpdfstring{$a>0,\ b<0$}{TEXT} branch)}

We begin with the branch $a>0$ and $b<0\,$, for which the scalar kinetic term is positive for all $\varphi\in\mathbb R\,$.
Integrating the canonical field relation in Eq.~\eqref{canonicalization} with $\theta(0)=0\,$, we obtain
\begin{align}
     \theta
     =
     3\sqrt{-\frac b2}\,
    \operatorname{arsinh}
    \left(\frac{\varphi}{3\sqrt{-ab}}\right)
    \,.   
\end{align}
Equivalently this is
\begin{align}
    \varphi(\theta)
    =3\sqrt{-ab}\sinh v
    \,, \quad
    v
    \equiv\frac{\sqrt2\,\theta}{3\sqrt{-b}}
    \,.  
\end{align}
For the quadratic Holst function, the Legendre map covers the full real $\varphi$ domain, and the canonical field takes values in $\theta\in\mathbb R\,$. The corresponding potential is $V(\theta)=U(3\sqrt{-ab}\sinh v)\,$, giving
\begin{align}
    V(\theta)
    =
    -\frac{9ab}{2\lambda}\sinh^2v
    \,, \quad
    m_\theta^2
    =
    \frac{2a}{\lambda}
    \,.  
\label{potential_1}
\end{align}
This potential has a minimum at $\theta=0$ and increases monotonically with $|\theta|$. 
Combining the scalar mass with the axial derivative coupling in Eq.~\eqref{couplings_explicit}, we find
\begin{align}
    m_\theta^2 C_{\theta A}^2(0)
    =
    \frac{1}{64\lambda}
    \,.   
\label{6.7}
\end{align}
For fixed $\lambda\,$, increasing $a$ raises the pseudo-scalar mass while reducing its axial derivative coupling at the minimum.
The parameter $b$ controls the nonlinear shape of the potential. 
Expanding around $\theta=0$, we obtain
\begin{align}
    V(\theta)
    =
    \frac a\lambda\theta^2
    -\frac{2a}{27\lambda b}\theta^4
    +O(\theta^6)
    \,.   
    \label{6.8}
\end{align}
Since $b<0\,$, the quartic coefficient is positive. Therefore, $b$ determines the leading scalar self-interaction and the characteristic field scale appearing in the potential and effective couplings.

At large $|\theta|$, the potential grows exponentially. Its cosmological behavior can be examined using the slow-roll parameters
\begin{align}
    \epsilon_V
    =
    \frac1{2\kappa^2}
    \left(\frac{V'}{V}\right)^2
    \,, \quad
    \eta_V
    =
    \frac1{\kappa^2}\frac{V''}{V}
    \,.  
\label{slow_roll_parameters}
\end{align}
For the potential in Eq.~\eqref{potential_1}, these become
 \begin{align}
    \epsilon_V
    &=
    \frac4{9\kappa^2(-b)}\coth^2v
    \,, \\
    \eta_V
    &=
    \frac4{9\kappa^2(-b)}
    \left(1+\coth^2v\right)
    \,.
\end{align}   
In the large-field limit, both parameters approach constants
\begin{align}
    \epsilon_V
    \rightarrow
    \frac4{9\kappa^2(-b)}
    \,, \quad
    \eta_V
    \rightarrow
    \frac8{9\kappa^2(-b)}
    \,.    
\end{align}
For sufficiently large $-b\,$, the potential allows a slow-roll regime at large field values. As the field approaches the minimum, $\epsilon_V$ increases and reaches unity at a finite field value, ending the slow-roll phase. The minimum allows subsequent oscillations of the massive pseudo-scalar, whose axial coupling to fermions provides a possible channel for transferring energy to matter when decays are kinematically allowed.

In the standard single-field slow-roll approximation, the potential also predicts
\begin{align}
    n_s
    \simeq
    1+\frac{8}{9\kappa^2(-b)}-\frac{r}{4}
    \,,
\end{align}
where $n_s$ and $r$ are the scalar spectral index and tensor-to-scalar ratio. For the observed scalar tilt, this relation gives a tensor amplitude above current CMB bounds~\cite{Planck:2018jri, BICEP:2021xfz}. Thus, while the hyperbolic potential supports slow-roll evolution, the quadratic benchmark is not a preferred model of primordial inflation.

The axial derivative coupling and four-fermion coefficients decrease at large $|\theta|$ following from Eq.~\eqref{couplings_explicit}. The scalar dynamics remains regular throughout this branch, while the strength of the induced fermionic interactions depends on the scalar background.

\subsection{Trigonometric potential and hilltop inflation (\texorpdfstring{$a>0,\ b>0$}{TEXT} branch)} 

For $a>0$ and $b>0\,$, the kinetic function is positive in the interval
$|\varphi|<3\sqrt{ab}\,.$
The canonical field is
\begin{align}
    \theta
    =
    3\sqrt{\frac b2}
    \arcsin\left(\frac{\varphi}{3\sqrt{ab}}\right)\,.   
\end{align}
Defining
\begin{align}
    u = \frac{\sqrt2\,\theta}{3\sqrt b}
    \,, \quad
    -\frac\pi2<u<\frac\pi2\,,
\end{align}
the quadratic Holst potential becomes
\begin{align}
    V(\theta)
    =
    \frac{9ab}{2\lambda}\sin^2u\,.   
\label{potential_2}
\end{align}
The potential has a minimum at $\theta=0$ and approaches the maximum value $9ab/(2\lambda)$ as $u\to\pm\pi/2\,$. Using $\sin^2u=(1-\cos2u)/2\,$, it can be written in the cosine form familiar from natural inflation~\cite{Freese:1990rb}.
The inflationary behavior can be examined through the slow-roll parameters defined in Eq.~\eqref{slow_roll_parameters}. For Eq.~\eqref{potential_2}, the slow-roll parameters read
\begin{align}
    \epsilon_V
    &=
    \frac{4}{9\kappa^2b} \cot^2u
    \,, \\
    \eta_V
    &=
    \frac{4}{9\kappa^2b}
    \left( \cot^2u-1 \right)
    \,.
\end{align}   
Around either boundary of the canonical field interval, we find
\begin{align}
    \epsilon_V
    \rightarrow0
    \,, \quad
    \eta_V
    \rightarrow
    -\frac4{9\kappa^2b}
    \,.
\end{align}
A slow-roll regime near the upper part of the potential requires $b$ to be sufficiently large, with $\kappa^2b\gg4/9\,$. In this regime, the field can evolve from a region near the hilltop of the potential toward the minimum at $\theta=0$.

The number of e-folds during slow roll is approximately
\begin{align}
    N
    \simeq
    \kappa^2\int_{\theta_{\rm end}}^{\theta_{\rm i}}
    \frac{V}{V'}\,d\theta
    \,.
\end{align}
For the positive-$u$ branch, this gives
\begin{align}
    N
    \simeq
    \frac{9\kappa^2b}{4}\ln\left(
    \frac{\cos u_{\rm end}}{\cos u_{\rm i}}
    \right)
    \, ,   
\label{e_fold}
\end{align}
where $0<u_{\rm end}<u_{\rm i}<\pi/2\,$. This result shows that the duration of inflation depends on $b$ and the initial field value.

Although the potential has the same functional form as a natural-inflation potential, the canonical field has a different origin and domain. In the present theory, $\theta$ is obtained by canonically normalizing the Legendre field $\varphi=f'(\chi)\,$. The interval $-\pi/2<u<\pi/2$ is not periodically identified, and the Legendre transformation does not introduce an axionic shift symmetry, which is a new class of shift-symmetry breaking, not the conventional one as in the literature~\cite{Pajer:2013fsa}.

The endpoints of the field interval are also related to the regularity of the torsion equations. 
In terms of $u$, the trace–axial determinant is
$D(\varphi)=ab\cos^2u$, which vanishes as $u\to\pm\pi/2$. 
The torsion equations therefore become degenerate at the field-domain boundaries.

This behavior is also reflected in the effective fermionic interactions. Using Eq.~\eqref{LST_effective} and the canonical field relation, the axial–axial coefficient becomes
\begin{align}
    C_{AA}(\theta)
    =
    -\frac{1}{256a} \sec^2 u
    \,. 
\label{CAA_branch_2}
\end{align}
The axial–axial interaction grows toward the field-domain boundaries, where the trigonometric potential approaches its hilltops. Combining Eqs.~\eqref{e_fold} and \eqref{CAA_branch_2}, we obtain
\begin{align}
    \frac{|C_{AA}(\theta_i)|}{|C_{AA}(\theta_{\rm{end}}|}
    \simeq
    \exp\left(\frac{8N}{9\kappa^2b}\right)
    \,. 
\end{align}
At fixed $b\,$, a longer slow-roll phase therefore corresponds to a stronger axial–axial interaction at the initial field value. The same region is associated with the degeneracy of the torsion equations at the field-domain boundary. This relation illustrates how the inflationary dynamics and the effective fermionic interactions are controlled by the same torsion parameters.

The change of sign of $K(\varphi)$ across $D(\varphi)=0$ raises the
question of whether the universe can cross the phantom divide, $w=-1$.
Such transitions have been studied by reconstructing scalar models from
a prescribed expansion history~\cite{NojiriOdintsov2006Phantom,CapozzielloEtAl2006Phantom},
including two-field models that admit stable crossings~\cite{SaitouNojiri2012}.
For a spatially flat FLRW universe sourced solely by the homogeneous
pseudo-scalar, the Friedmann equations give
$-2\dot H=\kappa^2 K(\varphi)\dot\varphi^2$.
For $a,b>0$, prescribing a linear sign change of $\dot H$ at $t=t_{\rm ph}$
in this relation yields a formal continuation of $\varphi(t)$ across
$\varphi^2=9ab$, with $D(\varphi(t))\propto(t-t_{\rm ph})^3$ to leading order.
However, Eq.~(\ref{degenerate_condition}) gives $T_0=-3\dot D/(4D)$, which diverges even though $\varphi(t)$ is smooth.
More generally, as long as $T_0$ remains finite and continuous, $D$ cannot
change sign in finite time. The two domains are therefore disconnected
under regular classical evolution.

\subsection{Exponential potential and quintessence (\texorpdfstring{$a=0,\ b<0$}{TEXT} branch)}

A different scalar potential arises when $a=0$ and $b<0$. In this case, the positive-kinetic domain consists of two disconnected regular branches, $\varphi>0$ and $\varphi<0$.
The canonical field is defined as
\begin{align}
    \theta
    =
    3\sqrt{-\frac b2}
    \ln\left(\frac{\varphi}{\varphi_*}\right)
    \, , \quad
    \varphi_*>0
    \,.    
\end{align}
The quadratic Holst potential then becomes
\begin{align}
    V(\theta)
    =
    \frac{\varphi_*^2}{2\lambda}
    \exp\left(
        \frac{2\sqrt2\,\theta}{3\sqrt{-b}}
    \right)
    \,.   
\end{align}
An equivalent potential is obtained on the negative-$\varphi$ branch. This exponential form is familiar from scalar-field quintessence models, where the slope of the potential determines the cosmological evolution~\cite{Copeland:1997et, Linder:2019caj}.

For a scalar-dominated solution, the equation-of-state parameter takes the form
\begin{align}
    w_\theta
    =
    -1
    +\frac{8}{27\kappa^2(-b)}
    \,.   
\end{align}
Accelerated expansion occurs when $w_\theta<-1/3$, giving
$ -b>4/(9\kappa^2)\,. $
The accelerating solution has $-1<w_\theta<-1/3\,$, with its equation of state determined by $b\,$. 
The pseudo-scalar evolves along the exponential potential, and its energy density is time-dependent. 
The limit of large $-b$ brings $w_\theta$ closer to $-1\,$, giving a quintessence-like accelerating background rather than an exact de Sitter solution.

The exponential potential decreases as $\theta\to-\infty$, corresponding to $\varphi\to0^+$. In this limit, the canonical field reaches infinite distance while the Legendre field approaches the degenerate point $D(\varphi)=0$. The fermionic interactions exhibit a corresponding change. In particular, Eq.~\eqref{LST_effective} gives
\begin{align}
    C_{AA}
    =
    \frac{9b}{256\varphi^2}
    \,. 
\end{align}
As $\varphi\to0\,$, the axial–axial coefficient grows in magnitude, and the derivative axial coupling is also enhanced. Thus, the asymptotic region approached by the accelerating scalar solution is accompanied by increasingly strong torsion-induced fermionic interactions. The late-time evolution in the presence of fermionic matter may therefore differ from the scalar-dominated solution.

\section{Summary and outlook}
\label{section_7}

The scalar dynamics and fermionic interactions in the nonlinear Holst gravity are closely connected through the underlying torsion sector.
On regular branches, eliminating torsion gives an effective theory of Einstein gravity coupled to a pseudo-scalar, whose kinetic structure is determined by the quadratic torsion parameters.
The same parameters also control the induced derivative couplings and four-fermion interactions.
These interactions are related rather than independent, providing a unified description of the pseudo-scalar dynamics and its coupling to matter.
One crucial feature is that the induced pseudo-scalar couplings are not protected by the shift symmetry, in contrast to the conventional ALP: the Legendre transformation does not introduce an axionic shift symmetry, which is a new class of shift-symmetry breaking.

The quadratic Holst model illustrates the physical consequences of this structure. The $a>0\,,\ b<0$ branch admits a ghost-free pseudo-scalar over the full real field domain, although its hyperbolic potential is insufficient to provide a viable inflationary scenario by current CMB constraints. 
The $a>0\,,\ b>0$ branch gives a natural-inflation-like potential on a finite field interval, with enhanced fermionic interactions near the degenerate boundaries. 
The $a=0,\ b<0$ branch instead admits accelerating scalar-dominated solutions through an exponential potential. 
These examples show that the cosmological interpretation of the pseudo-scalar depends not only on its potential but also on the allowed field domain and its interactions with matter.

We now comment on our results and remark on prospects for future work.
We first discuss the early-universe dynamics of the torsion-induced couplings, then their present-day phenomenological implications, and finally possible extensions of the present framework toward the dark sector.

\paragraph{\it Early-universe dynamics.}
\begin{itemize}

\item
A defining feature of the present pseudo-scalar is that its couplings to matter are not protected by a shift symmetry.
In conventional ALP constructions, the shift symmetry forces the couplings to appear only through derivatives of the field with constant coefficients, so that the interaction strength is a single free parameter.
Here, by contrast, the Legendre transformation does not generate an axionic shift symmetry, and the coupling functions in Eq.~\eqref{couplings_explicit} depend nontrivially on $\theta$ (or equivalently on $\varphi$).
This field dependence is a genuine prediction of the torsion sector, fixed by the parameters $a$ and $b$, rather than an independent coupling.
It offers several phenomenological handles that are absent in conventional ALP cosmology.
In particular, the axial derivative coupling $C_{\theta A}(\theta)\,\partial_\mu\theta\,J_A^\mu$ and the four-fermion term $C_{AA}(\theta)\,J_{A\mu}J_A^\mu$ are both field dependent.
During reheating or preheating, the efficiency of non-perturbative particle production is, therefore, controlled by the trajectory of $\theta$ and by $(a,b)$, rather than by a constant coupling.
This distinguishes the present scenario from ALP-inflaton preheating, where the resonance structure is fixed by a single constant coupling; a dedicated Floquet analysis would be required to quantify the difference.

\item
In addition to the field dependence discussed above, another characteristic feature is the drastic enhancement of the pseudo-scalar--matter couplings near the loci where the torsion Hessian degenerates.
On the $a=0,\,b<0$ branch, Eq.~\eqref{LST_effective} gives $C_{AA}=9b/(256\varphi^2)$, which grows without bound as $\varphi\to0$.
On the $a>0,\,b>0$ branch, Eq.~\eqref{CAA_branch_2} gives $C_{AA}=-(1/256a)\sec^2 u$, which grows as $u\to\pm\pi/2$.
In both cases, the enhancement is a derived consequence of the torsion structure, not an assumption.
It is precisely in these regimes that non-perturbative particle production is expected to be most efficient, so the enhancement is directly relevant to axionic preheating and to the comparison with conventional ALP-inflaton scenarios.

This enhancement must, however, be interpreted with care.
The loci $\varphi\to0$ and $u\to\pm\pi/2$ are exactly where $D(\varphi)\to0$, i.e.\ where the trace--axial Hessian becomes degenerate and the regular scalar--tensor description breaks down.
The enhanced-coupling regime is therefore also the regime in which the effective theory is least under control.
A reliable calculation of preheating in this region requires either a UV completion or a careful treatment of the degenerate limit, and we regard this as an important open problem.
We also note that the enhancement is branch dependent: on the $a>0,\,b<0$ branch, $C_{AA}=-(1/256a)\operatorname{sech}^2 v$ instead decreases at large $|\theta|$, as observed in Section~\ref{section_6}.
Any phenomenological statement about the enhancement must therefore specify the branch under consideration.

\item
The vector-current derivative coupling in Eq.~\eqref{canonical_action},
\begin{align}
C_{\theta V}(\theta)\,\partial_\mu\theta\,J_V^\mu
=
\hat\nabla_\mu\!\left(F_V J_V^\mu\right)
-F_V\,\hat\nabla_\mu J_V^\mu\,,
\qquad
F_V'(\theta)=C_{\theta V}(\theta)\,,
\label{eq:chem_potential}
\end{align}
deserves a separate comment.
For the free Dirac current, $\hat\nabla_\mu J_V^\mu=0$ identically, and the operator reduces to a total derivative that can be removed by a local phase redefinition of the fermion field, as noted in Section~\ref{section_4}.
In the interacting effective theory, however, the four-fermion terms $C_{VV}J_{V\mu}J_V^\mu$ and $C_{AV}J_{A\mu}J_V^\mu$ break the conservation of the vector current, so $\hat\nabla_\mu J_V^\mu\neq0$ and the second term in Eq.~\eqref{eq:chem_potential} is not a total derivative.
It then acts as a field-dependent chemical potential for the vector charge, violating the $C$ and $CP$ invariance, which is the so-called original spontaneous baryogenesis scenario~\cite{Cohen:1987vi}, or the related extension for leptogenesis via the axion(-like) scalar oscillation~\cite{Kusenko:2014uta, Ibe:2015nfa, Daido:2015gqa, Takahashi:2015waa, Adshead:2015jza, Takahashi:2015ula, Kusenko:2016vcq, Maleknejad:2016dci, DeSimone:2016ofp, DeSimone:2016juo, Son:2018avk, Dasgupta:2018eha, Bae:2018mlv, Domcke:2019qmm, Wu:2020pej, Berbig:2023uzs}, and the Higgs-like field relaxation or inflation~\cite{Kusenko:2014lra, Yang:2015ida, Pearce:2015nga, Gertov:2016uzs, Kawasaki:2017ycl, Wu:2019ohx, Lee:2020yaj, Cado:2021bia, Wang:2024tda}.

This dynamic $CP$ violation requires $\dot\theta\neq0$, i.e.\ a rolling pseudo-scalar background, and $\hat\nabla_\mu J_V^\mu\neq0$, i.e.\ the interaction-induced non-conservation of the vector current.
Both conditions are local non-equilibrium/non-adiabatic features of the early universe, which is precisely the regime in which spontaneous baryogenesis operates.
On the $a>0,\,b<0$ branch, $C_{\theta V}(\theta)=-(c_V/\sqrt{-2b})\tanh v$ is odd in $\theta$, so $F_V$ is even, and the operator has the parity expected for a pseudo-scalar--vector coupling; the corresponding structure on the other branches should be checked branch by branch.

Two caveats must be stated explicitly before this prospect can be pursued quantitatively.
First, the enhancement discussed above occurs in the axial four-fermion coefficient $C_{AA}$, not in $C_{\theta V}$: on the $a=0,\,b<0$ branch $C_{AA}=9b/(256\varphi^2)$ diverges as $\varphi\to0$, whereas $C_{\theta V}$ on that branch has not been given explicitly and must be computed to see whether it is similarly enhanced.
The two operators are distinct, and the enhancement of the axial sector does not automatically enhance the chemical-potential source.
Second, the statement that $\varphi\to0$ is a ``massless point'' is not implied by the present action: the fermion mass $m_\psi$ is an independent parameter, and $\varphi\to0$ is where the trace--axial Hessian degenerates ($D(\varphi)\to0$), not where the fermion becomes massless.
A $\varphi$-dependent Yukawa coupling would be required to make this identification, and its effect on the effective potential and on the scalar--tensor description would have to be analyzed separately.

Subject to these caveats, the operator structure in Eq.~\eqref{eq:chem_potential} provides a natural setting for a dynamically generated baryon/lepton asymmetry tied to the same torsion parameters that control the pseudo-scalar dynamics.
A quantitative estimate of the asymmetry would require the $\theta$ velocity at the epoch of the relevant $B$-violating process, the rate of $\hat\nabla_\mu J_V^\mu$ induced by the four-fermion interactions, and a transport/Boltzmann analysis including washout effects; we leave this to future work.

\item
The rolling phase invoked in the baryogenesis discussion above requires an initial displacement of $\theta$ from its minimum.
In the present framework, the origin of this displacement is branch dependent.
On the exponential branch ($a=0,\,b<0$), the potential admits a tracker attractor, so the late-time evolution is largely independent of the initial condition, in close analogy with exponential quintessence~\cite{Copeland:1997et, Linder:2019caj}.
On the hyperbolic and trigonometric branches, no such attractor is present, and the displacement must be set by early-universe dynamics.

For the trigonometric branch, the finite-temperature effective potential generated by the non-shift-symmetric couplings stabilizes the symmetric point $\theta=0$: the thermal correction raises the curvature there, and as the temperature drops, the zero-temperature minimum remains at $\theta=0$ with positive curvature.
Thermal trapping therefore does not produce a displacement on this branch, and the same conclusion holds on the hyperbolic branch.
The displacement must instead arise from a non-thermal mechanism.

\item
A candidate is suggested by the inflationary chiral phase diagram of Ref.~\cite{Fujikura:2025xgl}: a rolling inflaton coupled to fermions through an axial derivative coupling generates an effective axial chemical potential $\mu_5=\dot\phi/f$, and in de Sitter space the Hubble parameter plays the role of temperature.
For sufficiently light fermion masses and large $\mu_5$, the $(\mu_5/H,\,H/\Lambda)$ plane contains a first-order chiral critical line, so that a slowly rolling inflaton trajectory can cross the line and trigger a first-order chiral phase transition during inflation.
The required axial coupling is already present in our effective action: after eliminating torsion, Eq.~\eqref{LST_effective} produces $C_{\theta A}(\theta)\,\partial_\mu\theta\,J_A^\mu$, so a rolling pseudo-scalar with $\dot\theta\neq0$ generates an effective axial chemical potential
\begin{align}
    \mu_5^{\rm eff}(\theta)
    \sim
    C_{\theta A}(\theta)\,\dot\theta
    \,,
\label{eq:mu5_eff}
\end{align}
which is the analogue of $\mu_5=\dot\phi/f$ in Ref.~\cite{Fujikura:2025xgl}.
Unlike the shift-symmetric case, $C_{\theta A}(\theta)$ is field dependent on the regular branches, so the trajectory in the $(\mu_5/H,\,H/\Lambda)$ plane is not a straight line but a curve determined by the torsion parameters.
This field dependence is an additional handle on the phase-diagram trajectory, and it is a distinctive feature of the present construction rather than an obstacle.

If the trajectory crosses the first-order line, the resulting chiral condensate couples back to $\theta$ through the four-fermion terms $C_{AA}J_{A\mu}J_A^\mu$ and $C_{AV}J_{A\mu}J_V^\mu$, and could displace $\theta$ from its symmetric-phase minimum.
The displacement would persist after the condensate melts at the end of inflation and could provide the initial condition for the subsequent rolling phase, thereby linking inflation, preheating, and baryogenesis within a single framework.
This chain would still, however, face three issues:
(i) the scale matching, since the analysis in Ref.~\cite{Fujikura:2025xgl} is formulated for QCD with $\Lambda\sim\mathcal O(\mathrm{GeV})$, whereas the relevant inflation scale requires a strongly coupled fermion sector with $\Lambda\sim H_{\rm inf}/(0.1)$; (ii) the backreaction of the condensate on $\theta$, which is a self-consistent two-field problem not treated in Ref.~\cite{Fujikura:2025xgl}; and (iii) whether the transition actually displaces $\theta$, rather than only the chiral condensate, which requires computing the effective potential for $\theta$ in the condensed phase and comparing it with the symmetric-phase potential.
We leave these questions to future work.

\item
If the rolling pseudo-scalar trajectory crosses the first-order chiral critical line as in Ref.~\cite{Fujikura:2025xgl}, the transition can also leave a gravitational-wave signature.
A first-order transition during inflation produces a stochastic GW background and may induce a large non-Gaussian signature through the soft mode associated with the critical point, as noted in Ref.~\cite{Fujikura:2025xgl}.
In the present framework, the transition is driven by the field-dependent axial chemical potential of Eq.~\eqref{eq:mu5_eff}, so the amplitude and peak frequency of the signal are controlled by the same torsion parameters $(a,b)$ that determine the potential and the fermionic couplings.
Moreover, because $\theta$ is parity odd and its couplings are not shift symmetric, the GW background need not be parity symmetric, which would distinguish it from the standard first-order-transition signal.
A quantitative estimate requires the bubble nucleation rate and the duration of the transition along the trajectory, and is left for future work.

\item
More generally, in the context of modified gravity, the pseudo-scalar induced from the gravity sector has been investigated in many ways.
As one example, Ref.~\cite{Alexander:2025szv} discusses a pseudo-scalar field induced from the Pontryagin density and explores applications for inflation, dark matter (DM), and DE.
Regardless of the background theory, the additional pseudo-scalar is the key to investigating new gravitational phenomena.
For instance, because the pseudo-scalar is parity odd and its couplings are not shift-symmetric, the production of chiral GWs during the post-inflationary era is in principle possible~\cite{Shiraishi:2016yun,Lue:1998mq,Saito:2007kt,Gluscevic:2010vv,Gerbino:2016mqb,Thorne:2017jft,Anand:2018mgf,Hu:2020rub,Modrekiladze:2022ioh,Alexander:2024klf,Su:2025nkl,Gorji:2026tln,Xu:2026ltq,Liang:2025vji,Rout:2026wrl}.
Whether the torsion parameters allow a sufficiently strong chiral signal is an open question that lies beyond the classical analysis of this work.

\end{itemize}

\paragraph{\it Present-day phenomenology.}
\begin{itemize}

\item
The non-shift-symmetry-protected axial coupling is directly relevant to laboratory and astrophysical searches for spin-dependent exotic forces.
For a massive Dirac fermion, the derivative coupling in Eq.~\eqref{canonical_action} is equivalent on shell to a pseudo-scalar Yukawa interaction,
\begin{align}
    C_{\theta A}(\theta)\,\partial_\mu\theta\,J_A^\mu
    & \simeq
    -2m_\psi C_{\theta A}(\theta)\,
    \theta\,\bar\psi i\gamma^5\psi
    +\cdots 
    \, , \\
    g_{p}^\psi(\theta)
    & \equiv
    2m_\psi C_{\theta A}(\theta)
    \,,
\end{align}
up to a total derivative and higher-order terms in the background expansion.
On the $a>0,\,b<0$ branch, this gives $ g_p^\psi(0)= m_\psi/4\sqrt{2a}$, where
\begin{align}
    g_p^\psi(\theta)
    =
    g_p^\psi(0)\,
    \operatorname{sech}\!\left(
        \sqrt2\,\theta/3\sqrt{-b}
    \right)
    \, ,
\end{align}  
So, the local fermion coupling and the mediator mass are not independent model parameters but are correlated by the torsion-sector parameters,
$m_\theta^2= 2a/\lambda$, and $ g_p^\psi(0)\,m_\theta = m_\psi / 4\sqrt{\lambda}$.
The exchange of $\theta$ therefore generates the spin-dependent potentials classified in the general axion/ALP-mediated-force framework~\cite{Moody:1984ba,Dobrescu:2006au,Fadeev:2018rfl}.
Since the present minimal model contains no unsuppressed scalar fermion coupling, the leading laboratory signal is the pure-pseudoscalar dipole--dipole interaction, while monopole--dipole searches become relevant if an independent scalar coupling to matter is present in a specific phenomenological realization.
Existing spin-dependent-force experiments can thus be reinterpreted as constraints on the torsion parameter space, rather than as bounds on an independent ALP coupling.

\item
Relevant experimental programs include polarized-electron/torsion-pendulum searches, atomic-magnetometer and comagnetometer limits on anomalous nuclear spin-dependent interactions, and dedicated axion-mediated-force proposals~\cite{Adelberger:2009zz,Heckel:2008hw,Terrano:2015sna,Vasilakis:2008yn,Arvanitaki:2014dfa,Lee:2018vaq,Crescini:2017uxs}.
For a given regular branch, the observed limit on $g_p^\psi g_p^{\psi'}$ at a force range $\lambda_\theta=m_\theta^{-1}$ maps directly to $(a,b,\lambda)$ through the relations above, with the ambient value of $\theta$ fixing the local normalization of the coupling.
This is a distinctive feature of the non-shift-symmetric construction: unlike the standard ALP effective field theory, where $m_a$ and derivative couplings are independent and field-independent
at leading order~\cite{Marsh:2015xka,Irastorza:2018dyq,Safronova:2017xyt,OHare:2020wah,Cong:2024qly}, and the force range, coupling strength, and background evolution are tied to the same scalar-tensor potential and to the same branch condition $D(\varphi)\neq0$.
A quantitative exclusion analysis should therefore combine laboratory spin-dependent-force limits with astrophysical/cosmological bounds on axion--fermion couplings, evaluated on each regular branch and, where relevant, in the density-dependent background discussed below.

\item
It is also interesting to note that the axial-current-dependent terms in Eq.~\eqref{scalar_field_equation} suggest that a nonzero axial density can act as a source for the pseudo-scalar, producing a density-dependent effective potential.
In a parity-violating medium, such as a magnetized compact star, the axial current $J_A^\mu$ is nonzero, and the terms $C_{AA}'(\theta)J_{A\mu}J_A^\mu$ and $C_{AV}'(\theta)J_{A\mu}J_V^\mu$ modify the scalar equation of motion.
This raises the possibility of a screening mechanism in which the pseudo-scalar is suppressed in dense environments, in the same manner as the chameleon mechanism of the modified gravity theories~\cite{Khoury:2003aq, Brax:2004qh}.
Whether such a regime actually exists depends on the sign and boundedness of the induced effective potential; since $C_{AA}(\theta)<0$ on the branches considered here, a stability analysis is required before a screening interpretation can be established.
If such screening occurs, its effect on the equation of state of magnetized
compact stars could provide a probe of the torsion parameters.

\end{itemize}

\paragraph{\it Dark sector and extensions.}
\begin{itemize}

\item
A related question is whether the pseudo-scalar can account for DM through coherent oscillations about a minimum.
In the present quadratic model, $f(\tilde R)=\frac{\lambda}{2}\tilde R^2$, the only scale available is the Planck scale: the coefficient $a=\alpha+1/(48\kappa^2)$ has a floor of order $\kappa^{-2}$ unless $\alpha$ is tuned to cancel it, and $\lambda$ is naturally of order $M_{\rm Pl}^{-2}$, so the curvature at $\theta=0$ is $m_\theta^2=2a/\lambda\sim M_{\rm Pl}^2$ on both the hyperbolic and trigonometric branches.
A Planck-scale pseudo-scalar is too heavy to be DM, and its oscillation energy density is Planckian unless the parameters and the initial displacement are fine-tuned.
The present setup therefore does not naturally provide a DM candidate.

\item
One possible extension is suggested by the scalaron DM scenario in $F(R)$ gravity~\cite{Katsuragawa:2016yir, Katsuragawa:2017wge, Katsuragawa:2018wbe, Chen:2019kcu, Chen:2022zkc}.
There, adding an $R^2$ term to the DE model caps the scalaron mass at $m_\phi^2\simeq1/(6\alpha)$ in the high-curvature regime, while the minimum of the potential sits at the DE scale $R_c\sim\Lambda$; the oscillation about this minimum then gives a DM candidate with $m_\phi\sim10^{-24}\,$eV in galaxies, and the DM and DE densities are comparable because they are set by the same scale~\cite{Katsuragawa:2017wge}.
The analogy to the Holst curvature would be to extend $f(\tilde R)$ by a term that produces a Legendre potential with a minimum at $\tilde{R}_0\sim\Lambda$, while the $\tilde{R}^2$ term controls the curvature at high $\tilde{R}$.
This would decouple the pseudo-scalar mass from the Planck scale and give a DE-scale minimum about which coherent oscillations could occur, in close analogy with the $F(R)$ scalaron scenario.

Indeed, viable DE models in $F(R)$ gravity utilize an even function of the Ricci scalar~\cite{Starobinsky:2007hu}, and thus, our present analysis is directly applicable to investigating the DE vacuum, late-time cosmology, and even a DM candidate in the nonlinear Holst curvature theory.
Whether the density-dependent mass and the fermionic couplings of the present model reproduce the chameleonic behavior of the $F(R)$ scalaron, and whether the oscillation amplitude can be set naturally by the early-universe dynamics, are questions that require a dedicated analysis and are left for future work.

\end{itemize}

The presently derived effective theory thus provides a starting point for studying cosmological perturbations, matter-dependent scalar evolution, and phenomenological constraints on torsion-induced fermionic interactions.
Further questions include the consistency of the theory near degenerate torsion configurations and its extension to realistic fermionic matter sectors.
Addressing these questions will help establish the physical viability of nonlinear Holst gravity beyond the classical regular branches considered here.

\begin{acknowledgments}
T.K. is supported by the National Natural Science Foundation of China (No.~12403003) and the National Key R\&D Program of China (No.~2021YFA0718500).
S.M. and J.W. were supported in part by the Seeds Funding of Jilin University. 
\end{acknowledgments}

\begin{appendices}

\section{Curvature decomposition in Riemann–Cartan geometry}
\label{Appendix A}

The decompositions of the Ricci scalar and the Holst pseudo-scalar in Eqs.~\eqref{Ricci_scalar_decomposition} and \eqref{Holst_scalar_decomposition} follow from the relation between torsion and contorsion. 
This appendix gives their derivation using the curvature and Levi-Civita tensor conventions introduced in Section~\ref{section_2}.

The affine connection can be decomposed as
\begin{align}
    \Gamma^\rho{}_{\mu\nu}
    =
    \hat\Gamma^\rho{}_{\mu\nu}
    +K^\rho{}_{\mu\nu}
    \,,
\label{A.1}
\end{align}
where $\hat\Gamma^\rho{}_{\mu\nu}$ is the Levi-Civita connection and $K^\rho{}_{\mu\nu}$ is the affine contorsion tensor. Since the Levi-Civita connection is symmetric in its lower indices, the torsion tensor satisfies
\begin{align}
    T^\rho{}_{\mu\nu}
    =
    K^\rho{}_{\mu\nu}
    -
    K^\rho{}_{\nu\mu}
    \,.
\label{A.2}
\end{align}
Metric compatibility implies
\begin{align}
    K_{\rho\mu\nu}
    =
    -K_{\nu\mu\rho}
    \,.
\label{A.3}
\end{align}
Combining Eqs.~\eqref{A.2} and \eqref{A.3}, we obtain
\begin{align}
    K_{\rho\mu\nu}
    =
    \frac{1}{2}
    \left(
        T_{\rho\mu\nu}
        -T_{\mu\nu\rho}
        +T_{\nu\rho\mu}
    \right)
    \,.  
\label{A.4}
\end{align}
The spin connection can similarly be decomposed as
\begin{align}
    \omega_{\mu ab}
    =
    \hat\omega_{\mu ab}+K_{\mu ab}
    \,.   
\end{align}
Using the tetrad postulate, the affine and spin contorsion tensors are related by
\begin{align}
    K^\rho{}_{\mu\nu}
    =
    e_a{}^\rho e^b{}_\nu K_\mu{}^a{}_b
    \,,   
\end{align}
or equivalently,
\begin{align}
    K_{\mu ab}
    =
    e_a{}^\rho e_b{}^\nu K_{\rho\mu\nu}
    \,.  
\label{A.7}
\end{align}
Here $K_{\mu ab}$ is antisymmetric in its Lorentz indices, as required by metric compatibility.

The Riemann–Cartan curvature tensor is defined by
\begin{align}
\begin{aligned}
    R^\rho{}_{\sigma\mu\nu}
    ={}&
    \partial_\mu\Gamma^\rho{}_{\nu\sigma}
    -\partial_\nu\Gamma^\rho{}_{\mu\sigma}
    +\Gamma^\rho{}_{\mu\lambda}
    \Gamma^\lambda{}_{\nu\sigma}
    -\Gamma^\rho{}_{\nu\lambda}
    \Gamma^\lambda{}_{\mu\sigma}
    \,.
\end{aligned}   
\end{align}
Substituting Eq.~\eqref{A.1} gives
\begin{align}
\begin{aligned}
    R^\rho{}_{\sigma\mu\nu}
    ={}
    \hat R^\rho{}_{\sigma\mu\nu}
    &+\hat\nabla_\mu K^\rho{}_{\nu\sigma}
    -\hat\nabla_\nu K^\rho{}_{\mu\sigma}
    \\
    &+K^\rho{}_{\mu\lambda} K^\lambda{}_{\nu\sigma}
    -K^\rho{}_{\nu\lambda} K^\lambda{}_{\mu\sigma}
    \,.
\end{aligned}  
\label{A.9}
\end{align}
And the Ricci scalar is
\begin{align}
\begin{aligned}
    R
    =
    \hat R
    & +g^{\sigma\nu} 
    \left(
        \hat\nabla_\rho K^\rho{}_{\nu\sigma}
        -\hat\nabla_\nu K^\rho{}_{\rho\sigma}
    \right)
    \\
    & +g^{\sigma\nu} 
    \left(
        K^\rho{}_{\rho\lambda}K^\lambda{}_{\nu\sigma}
        -K^\rho{}_{\nu\lambda} K^\lambda{}_{\rho\sigma}
    \right)
    \,.
\end{aligned}   
\label{A.10}
\end{align}
From Eq.~\eqref{A.4}, the two relevant contorsion traces are
\begin{align}
    K^\rho{}_{\rho\mu}
    =
    -T_\mu
    \,, \quad
    g^{\mu\nu}K^\rho{}_{\mu\nu}
    =
    T^\rho
    \,,   
\end{align}
where $T_\mu=T^\nu{}_{\mu\nu}\,$. Therefore, the derivative terms reduce to
\begin{align}
    g^{\sigma\nu}\left(
    \hat\nabla_\rho K^\rho{}_{\nu\sigma}
    -\hat\nabla_\nu K^\rho{}_{\rho\sigma}
    \right)
    =
    2\hat\nabla_\mu T^\mu
    \,. 
\end{align}
The quadratic contorsion terms can be expressed in terms of torsion. Using Eq.~\eqref{A.4}, we find
\begin{align}
    g^{\sigma\nu}
    K^\rho{}_{\rho\lambda}K^\lambda{}_{\nu\sigma}
    =
    -T_\mu T^\mu
    \,,  
\label{A.13}
\end{align}
and
\begin{align}
    g^{\sigma\nu}
    K^\rho{}_{\nu\lambda}K^\lambda{}_{\rho\sigma}
    =
    -\frac{1}{4}T_{\rho\mu\nu}T^{\rho\mu\nu}
    -\frac{1}{2}T_{\rho\mu\nu}T^{\mu\rho\nu}
    \,.
\label{A.14}
\end{align}
Equation \eqref{A.10} then becomes
\begin{align}
    R={}
    \hat R
    +2\hat\nabla_\mu T^\mu
    -T_\mu T^\mu
    +\frac14T_{\rho\mu\nu}T^{\rho\mu\nu}
    +\frac12T_{\rho\mu\nu}T^{\mu\rho\nu}
    \,. 
\label{A.15}
\end{align}
To obtain the irreducible decomposition, we substitute Eq.~\eqref{irreducible_decomposition},
\begin{align}
    T^\rho{}_{\mu\nu}
    =
    \frac{1}{3} 
    \left(
        \delta^\rho_\nu T_\mu
        -\delta^\rho_\mu T_\nu
    \right)
    +\frac16\epsilon^\rho{}_{\mu\nu\lambda} S^\lambda
    +q^\rho{}_{\mu\nu}
    \,,
\label{A.16}
\end{align}
where the tensor component satisfies
\begin{align}
    q^\nu{}_{\mu\nu}
    =0
    \,, \quad
    \epsilon^{\mu\nu\rho\sigma}q_{\nu\rho\sigma}
    =0
    \,.  
\label{A.17}
\end{align}
The second condition also implies
\begin{align}
    q_{\rho\mu\nu}
    +q_{\mu\nu\rho}
    +q_{\nu\rho\mu}
    =0
    \,.    
\label{A.18}
\end{align}
With the convention
\begin{align}
    \epsilon^{0123}
    =
    \frac{1}{\sqrt{-g}}
    \,, \quad
    \epsilon_{0123}
    =
    -\sqrt{-g}
    \,,   
\end{align}
the epsilon contraction needed for the axial contribution is
\begin{align}
    \epsilon_{\mu\nu\rho\sigma}
    \epsilon^{\mu\nu\rho\lambda}
    =
    -6\,\delta_\sigma^\lambda
    \,.   
\end{align}
The contractions of the trace, axial, and tensor components give
\begin{align}
    \begin{aligned}
    T_{\rho\mu\nu}T^{\rho\mu\nu}
    &=
    \frac{2}{3}T_\mu T^\mu
    -\frac{1}{6}S_\mu S^\mu
    +q_{\rho\mu\nu}q^{\rho\mu\nu}
    \,, \\
    T_{\rho\mu\nu}T^{\mu\rho\nu}
    &=
    \frac{1}{3}T_\mu T^\mu
    +\frac{1}{6}S_\mu S^\mu
    +\frac{1}{2}q_{\rho\mu\nu}q^{\rho\mu\nu}
    \,.
\end{aligned} 
\label{A.21}
\end{align}
The mixed contractions between different irreducible components vanish by the trace and axial conditions on $q^\rho{}_{\mu\nu}\,$. In particular, the tensor contribution to the second contraction follows from Eq.~\eqref{A.18}:
\begin{align}
    q_{\rho\mu\nu}q^{\mu\rho\nu}
    =
    \frac12q_{\rho\mu\nu}q^{\rho\mu\nu}
    \,.
\end{align}
Substituting Eq.~\eqref{A.21} into Eq.~\eqref{A.15}, we obtain
\begin{align}
    R
    =
    \hat{R}
    +2\hat\nabla_\mu T^\mu
    -\frac{2}{3} T_\mu T^\mu
    +\frac{1}{24} S_\mu S^\mu
    +\frac{1}{2} q_{\rho\mu\nu}q^{\rho\mu\nu}
    \,,
\end{align}
which reproduces Eq.~\eqref{Ricci_scalar_decomposition}.

For the Holst pseudo-scalar, we use the definition
\begin{align}
    \tilde{R}
    =
    \epsilon^{\mu\nu\rho\sigma}R_{\mu\nu\rho\sigma}
    \,.  
\end{align}
The Levi-Civita curvature satisfies $\epsilon^{\mu\nu\rho\sigma}\hat R_{\mu\nu\rho\sigma}=0$ by the first Bianchi identity. Contracting Eq.~\eqref{A.9} with the Levi-Civita tensor gives
\begin{align}
    \tilde{R}
    =
    2\hat\nabla_\rho\left(
    \epsilon^{\mu\nu\rho\sigma}K_{\mu\sigma\nu}\right)
    +2\epsilon^{\mu\nu\rho\sigma}
    K_{\mu\rho\lambda}K^\lambda{}_{\sigma\nu}
    \,.   
\end{align}
The first term depends only on the totally antisymmetric part of contorsion. From Eqs.~\eqref{A.4} and \eqref{A.16},
\begin{align}
\begin{aligned}
    \epsilon^{\mu\nu\rho\sigma}K_{\mu\sigma\nu}
    &=
    \frac{1}{12}
    \epsilon^{\mu\nu\rho\sigma}
    \epsilon_{\mu\sigma\nu\lambda}S^\lambda
    \\
    &=
    -\frac{1}{2} S^\rho
    \,.  
\end{aligned}
\end{align}
Consequently, the derivative contribution is
\begin{align}
    2\hat\nabla_\rho\left(
    \epsilon^{\mu\nu\rho\sigma}K_{\mu\sigma\nu}\right)
    =
    -\hat\nabla_\rho S^\rho
    \,.    
\end{align}
The quadratic contribution can be rewritten using Eq.~\eqref{A.4}:
\begin{align}
    2\epsilon^{\mu\nu\rho\sigma}
    K_{\mu\rho\lambda}K^\lambda{}_{\sigma\nu}
    =
    \frac{1}{2}
    \epsilon^{\mu\nu\rho\sigma}
    T^\lambda{}_{\mu\nu}T_{\lambda\rho\sigma}
    \,.   
\end{align}
Together with the divergence term, this relation gives the component form of the Nieh–Yan identity in our conventions~\cite{Nieh:1981ww}.

Substituting Eq.~\eqref{A.16} into the quadratic torsion contraction, the pure trace and pure axial contributions vanish. The mixed terms involving $q^\rho{}_{\mu\nu}$ also vanish because its trace and axial parts are zero. The remaining terms are
\begin{align}
\begin{aligned}
    \frac{1}{2}
    \epsilon^{\mu\nu\rho\sigma}
    T^\lambda{}_{\mu\nu}T_{\lambda\rho\sigma}
    =
    &\frac{1}{18}
    \epsilon^{\mu\nu\rho\sigma}
    \left(
        \delta^\lambda_\nu T_\mu
        -\delta^\lambda_\mu T_\nu
    \right)
    \epsilon_{\lambda\rho\sigma\eta}S^\eta
    \\
    &+\frac{1}{2}
    \epsilon^{\mu\nu\rho\sigma}
    q^\lambda{}_{\mu\nu}q_{\lambda\rho\sigma}
    \, .
\end{aligned}
\end{align}
Using the antisymmetry of the Levi-Civita tensor, the trace–axial contribution simplifies to
\begin{align}
    \frac{1}{18}
    \epsilon^{\mu\nu\rho\sigma}
    \left(
        \delta^\lambda_\nu T_\mu
        -\delta^\lambda_\mu T_\nu
    \right)
    \epsilon_{\lambda\rho\sigma\eta}S^\eta
    =
    \frac{1}{9}
    \epsilon^{\mu\nu\rho\sigma}
    \epsilon_{\nu\rho\sigma\eta}
    T_\mu S^\eta
    \,.
\end{align}
Since
$\epsilon^{\mu\nu\rho\sigma}
\epsilon_{\nu\rho\sigma\eta}
=
6\delta^\mu_\eta\,,$
this term becomes
\begin{align}
    \frac{1}{9}
    \epsilon^{\mu\nu\rho\sigma}
    \epsilon_{\nu\rho\sigma\eta}
    T_\mu S^\eta
    =
    \frac{2}{3}T_\mu S^\mu
    \,.    
\end{align}
Combining the derivative and quadratic contributions, we finally obtain
\begin{align}
    \tilde R
    =
    -\hat\nabla_\mu S^\mu
    +\frac{2}{3} S_\mu T^\mu
    +\frac{1}{2} \epsilon^{\alpha\beta\mu\nu}
    q^\lambda{}_{\alpha\beta}q_{\lambda\mu\nu}
    \,,
\end{align}
which reproduces Eq.~\eqref{Holst_scalar_decomposition}.

The curvature decompositions can now be substituted into the scalar–tensor action \eqref{scalar_tensor_action}. 
After integrating the divergence terms by parts, the trace–axial contribution takes the form
\begin{align}
    aS_\mu S^\mu
    +bT_\mu T^\mu
    +\frac{2\varphi}{3}S_\mu T^\mu
    +S^\mu\partial_\mu\varphi
    \,,    
\end{align}
where
\begin{align}
    a
    =\alpha+\frac1{48\kappa^2}
    \,, \quad
    b=
    \beta-\frac1{3\kappa^2}
    \,.   
\end{align}
And the tensor contribution is
\begin{align}
    \mathcal L_q
    =
    \left(\gamma+\frac1{4\kappa^2}\right)
    q_{\mu\nu\rho}q^{\mu\nu\rho}
    +\frac{\varphi}{2}
    \epsilon^{\alpha\beta\mu\nu}
    q^\lambda{}_{\alpha\beta}q_{\lambda\mu\nu}
    \,.
\end{align}

\section{Minimal Dirac coupling and axial torsion}
\label{Appendix B}

This appendix derives the torsion-dependent part of the Hermitian Dirac Lagrangian and shows that minimal coupling involves only axial torsion.

The Dirac Lagrangian is
\begin{align}
    \mathcal L_D
    =
    \frac{i}{2}\left[
    \bar\psi\gamma^\mu D_\mu\psi
    -(D_\mu\bar\psi)\gamma^\mu\psi
    \right]
    -m\bar\psi\psi
    \,,   
\label{B.1}
\end{align}
where the spinor covariant derivatives are defined by
\begin{align}
    D_\mu\psi
    =
    \partial_\mu\psi
    -\frac{i}{2}\omega_{\mu ab}\mathcal J^{ab}\psi
    \,,  
\end{align}
and
\begin{align}
    D_\mu\bar\psi
    =
    \partial_\mu\bar\psi
    +\frac{i}{2}\omega_{\mu ab}\bar\psi\mathcal J^{ab}
    \,.   
\end{align}

We use the convention
\begin{align}
    \mathcal J^{ab}
    =
    -\frac{i}{4}[\gamma^a,\gamma^b]
    \,, \quad
    \{\gamma^a,\gamma^b\}
    =
    -2\eta^{ab}
    \,,
\end{align}
together with
\begin{align}
    \gamma^5
    =
    i\gamma^0\gamma^1\gamma^2\gamma^3
    \,, \quad
    \gamma^{abc}
    \equiv
    \gamma^{[a}\gamma^b\gamma^{c]}
    =
    -i\epsilon^{abcd}\gamma_d\gamma^5
    \,.
\label{B.4}
\end{align}

\subsection{Spin connection decomposition}

We decompose the spin connection into its Levi-Civita part and spin contorsion:
\begin{align}
    \omega_{\mu ab}
    =
    \hat\omega_{\mu ab}
    +K_{\mu ab}\,.    
\end{align}
Accordingly, the spinor covariant derivatives become
\begin{align}
    D_\mu\psi
    =
    \hat D_\mu\psi
    -\frac{i}{2}K_{\mu ab}\mathcal J^{ab}\psi
    \,,   
\end{align}
and
\begin{align}
    D_\mu\bar\psi
    =
    \hat D_\mu\bar\psi
    +\frac{i}{2}K_{\mu ab}\bar\psi\mathcal J^{ab}
    \,.  
\end{align}
Substituting these expressions into Eq.~\eqref{B.1}, we separate the Lagrangian into its torsion-free and contorsion-dependent parts:
\begin{align}
    \mathcal{L}_D
    =
    \mathcal{L}_D^{\mathrm{LC}}
    +\Delta \mathcal{L}_D
    \,,   
\end{align}
where
\begin{align}
    \mathcal{L}_D^{\mathrm{LC}}
    =
    \frac{i}{2}
    \left[
        \bar\psi\gamma^\mu\hat D_\mu\psi
        -(\hat D_\mu\bar\psi)\gamma^\mu\psi
    \right]
    -m\bar\psi\psi
    \,. 
\end{align}
The contorsion contribution is
\begin{align}
\begin{aligned}
    \Delta \mathcal{L}_D
    &=
    \frac{1}{4} K_{\mu ab}\bar\psi
    \left(
        \gamma^\mu\mathcal J^{ab}
        +\mathcal J^{ab}\gamma^\mu
    \right)\psi
    \\
    &=
    \frac{1}{4} K_{\mu ab}
    \bar\psi
    \{\gamma^\mu,\mathcal J^{ab}\}
    \psi\,.
\end{aligned}    
\label{B.10}
\end{align}

\subsection{Gamma-matrix reduction}

To simplify Eq.~\eqref{B.10}, we introduce
\begin{align}
    \gamma^{ab}\equiv\gamma^{[a}\gamma^{b]}
    =\frac12[\gamma^a,\gamma^b]
    \,,
\end{align}
so that
\begin{align}
     \mathcal J^{ab}
     =
     -\frac{i}{2}\gamma^{ab}
     \,.   
\end{align}
The Clifford algebra gives
\begin{align}
    \{\gamma^c,\gamma^{ab}\}
    =
    2\gamma^{cab}
    \,.   
\end{align}
As a result, we obtain
\begin{align}
    \{\gamma^c,\mathcal J^{ab}\}
    =
    -i\gamma^{cab}
    \,.    
\end{align}
Using $\gamma^\mu=e_c{}^\mu\gamma^c$ and defining
$K_{cab}\equiv e_c{}^\mu K_{\mu ab}\,,$
Eq.~\eqref{B.10} becomes
\begin{align}
    \Delta\mathcal L_D
    =
    -\frac{i}{4}
    K_{cab}\bar\psi\gamma^{cab}\psi
    \,.   
\end{align}
Applying the triple-gamma identity in Eq.~\eqref{B.4}, we obtain
\begin{align}
\begin{aligned}
    \Delta\mathcal L_D
    &=
    -\frac{1}{4}
    K_{cab}\epsilon^{cabd}
    \bar\psi\gamma_d\gamma^5\psi
    \\
    &=
    -\frac{1}{4}
    K_{cab}\epsilon^{cabd}J_{Ad}\,,
\end{aligned}   
\label{B.15}
\end{align}
where
\begin{align}
    J_A^d\equiv\bar\psi\gamma^d\gamma^5\psi    
\end{align}
is the axial current.
Equation \eqref{B.15} shows that the minimal Dirac coupling depends only on the totally antisymmetric part of the spin contorsion.

\subsection{Irreducible torsion components}

Using Eq.~\eqref{A.7}, the spin contorsion in a local Lorentz frame is
\begin{align}
    K_{abc}
    \equiv 
    e_a{}^\mu e_b{}^\rho e_c{}^\nu K_{\rho\mu\nu}
    =\frac12(T_{bac}-T_{acb}+T_{cba}.
    \label{B.17}
\end{align}
where all indices are lowered with the local Lorentz metric.

The contraction with the Levi-Civita tensor selects the totally antisymmetric part of $K_{abc}\,$. From the torsion decomposition in Eq.~\eqref{irreducible_decomposition}, the axial component is
\begin{align}
    T_{abc}^{(S)}
    =
    \frac{1}{6} \epsilon_{abcd}\,S^d
    \,.   
\end{align}

For this component, Eq.~\eqref{B.17} gives
\begin{align}
    K_{abc}^{(S)}
    =
    -\frac12T_{abc}^{(S)}
    =
    -\frac1{12}\epsilon_{abcd}S^d
    \,.    
\end{align}
The trace component does not contribute to the totally antisymmetric projection. The tensor component also gives no contribution because its axial part vanishes by Eq.~\eqref{tensor_component_relation}. Therefore,
\begin{align}
\begin{aligned}
    K_{cab}\epsilon^{cabd}
    &=
    -\epsilon^{dabc} K_{abc}
    \\
    &=
    \frac12\epsilon^{dabc}T_{abc}
    \\
    &=
    \frac{1}{2} S^d.
\end{aligned}   
\end{align}
Substituting this result into Eq.~\eqref{B.15}, we finally obtain
\begin{align}
    \Delta\mathcal L_D
    =
    -\frac{1}{8} S_\mu J_A^\mu
    \,.    
\end{align}
So the minimally coupled Dirac Lagrangian in Riemann–Cartan geometry is
\begin{align}
    \mathcal L_D
    =
    \mathcal{L}_D^{\mathrm{LC}}
    -\frac{1}{8} S_\mu J_A^\mu
    \,.   
\end{align}
Neither the torsion trace nor the tensor component contributes to minimal Dirac coupling.

In the present theory, we additionally introduce the parity-even nonminimal interaction $c_VT_\mu J_V^\mu\,$, as specified in Eq.~\eqref{L_int}. 
This term provides a source for the trace component of torsion. Since neither interaction contains the tensor component $q^\rho{}_{\mu\nu}\,$, its field equation remains unchanged, and its solution is still $q^\rho{}_{\mu\nu}=0$ under the nondegeneracy condition $c^2+\varphi^2\neq0\,$.


\section{Tetrad variation and energy–momentum tensor}
\label{Appendix C}

The effective energy–momentum tensor is obtained by varying the matter action with respect to the metric. 
Since the Dirac Lagrangian depends explicitly on the tetrad and the Levi-Civita spin connection, its metric variation is evaluated through the tetrad. 
This appendix derives the Dirac and interaction contributions to the energy–momentum tensor and the on-shell expression given in Section~\ref{section_5}.

\subsection{Tetrad and spin connection variations}

The spacetime metric is related to the tetrad by the relation
\begin{align}
     g^{\mu\nu}
    =
    \eta^{ab}e_a{}^\mu e_b{}^\nu
    \,.   
\end{align}
A general tetrad variation contains a symmetric variation of the metric and a local Lorentz rotation. To obtain the symmetric energy–momentum tensor, we choose the variation without an additional local Lorentz rotation:
\begin{align}
    \delta e_a{}^\mu
    =
    \frac12 e_{a\nu}\delta g^{\mu\nu}\,. 
\label{C.2}
\end{align}
The corresponding variations of the inverse tetrad, curved gamma matrices, and volume element are
\begin{align}
\begin{aligned}
    \delta e^a{}_\mu
    =\frac12 e^{a\nu}\delta g_{\mu\nu}
    \,, \\
    \delta\gamma^\mu
    =\frac12\gamma_\nu\delta g^{\mu\nu}
    \,, \\
    \delta e
    =
    -\frac12e\,g_{\mu\nu}\delta g^{\mu\nu}\,,
\end{aligned}   
\label{C.3}
\end{align}
where $e=\sqrt{-g}\,$.

The Levi-Civita spin connection is determined by the tetrad postulate,
\begin{align}
    \hat\nabla_\mu e^a{}_\nu
    =
    \partial_\mu e^a{}_\nu
    +\hat\omega_\mu{}^a{}_b e^b{}_\nu
    -\hat\Gamma^\rho{}_{\mu\nu}e^a{}_\rho
    =0\,.    
\end{align}
Its variation satisfies
\begin{align}
    \hat\nabla_\mu\delta e^a{}_\nu
    +\delta\hat\omega_\mu{}^a{}_b e^b{}_\nu
    -\delta\hat\Gamma^\rho{}_{\mu\nu}e^a{}_\rho
    =0\,.   
\end{align}
Using Eq.~\eqref{C.3} and the variation of the Levi-Civita connection
\begin{align}
    \delta\hat\Gamma^\rho{}_{\mu\nu}
    =\frac12g^{\rho\sigma}\big(
    \hat\nabla_\mu\delta g_{\nu\sigma}
    +\hat\nabla_\nu\delta g_{\mu\sigma}
    -\hat\nabla_\sigma\delta g_{\mu\nu}
    \big)\,, 
\end{align}
we obtain
\begin{align}
    \delta\hat\omega_{\mu ab}
    =
    \frac12e_a{}^\rho e_b{}^\nu
    \left(
    \hat\nabla_\nu\delta g_{\rho\mu}
    -\hat\nabla_\rho\delta g_{\nu\mu}
    \right)\,.    
\label{C.7}
\end{align}
This expression is used to evaluate the spin connection contribution to the Dirac variation.

\subsection{Dirac and interaction energy–momentum tensors}

The torsion-free Hermitian Dirac Lagrangian is
\begin{align}
    \mathcal L_D^{\mathrm{LC}}
    =
    \frac{i}{2}\left[
    \bar\psi\gamma^\mu\hat D_\mu\psi
    -(\hat D_\mu\bar\psi)\gamma^\mu\psi
    \right]
    -m\bar\psi\psi
    \,.   
\end{align}
We vary the tetrad while keeping $\psi$ and $\bar\psi$ fixed. The variation of the Lagrangian is
\begin{align}
\begin{aligned}
    \delta\mathcal L_D^{\mathrm{LC}}
    ={}
    \frac{i}{2}
    \left[
        \bar\psi\,\delta\gamma^\mu\hat D_\mu\psi
        -(\hat D_\mu\bar\psi)\delta\gamma^\mu\psi
    \right]
    +\frac{1}{4} \delta \hat{\omega}_{\mu ab}
    \bar\psi\{\gamma^\mu,\mathcal J^{ab}\}\psi
    \,.
\end{aligned}
\label{C.9}
\end{align}
The second term of Eq.~\eqref{C.9} comes from the variation of the spinor covariant derivatives. Using the gamma-matrix identity derived in Appendix~\ref{Appendix B},
\begin{align}
    \{\gamma^c,\mathcal J^{ab}\}
    =
    -i\gamma^{cab}
    \,,    
\end{align}
the spin connection contribution becomes
\begin{align}
    \delta_{\omega}\mathcal L_D^{\mathrm{LC}}
    =
    -\frac{i}{4}
    e_c{}^\mu\delta\hat\omega_{\mu ab}
    \bar\psi\gamma^{cab}\psi
    \,.   
\end{align}
Substituting Eq.~\eqref{C.7}, we find
\begin{align}
    e_c{}^\mu\delta\hat\omega_{\mu ab}\gamma^{cab}
    =
    \frac12e_c{}^\mu e_a{}^\rho e_b{}^\nu
    \gamma^{cab}\left(
    \hat\nabla_\nu\delta g_{\rho\mu}
    -\hat\nabla_\rho\delta g_{\nu\mu}
    \right)
    =0
    \,.
\end{align}
The last equality follows from the total antisymmetry of $\gamma^{cab}$ and the symmetry of $\delta g_{\mu\nu}$. 
Therefore, the Levi-Civita spin connection does not contribute to the Dirac Lagrangian variation for the symmetric tetrad variation in Eq.~\eqref{C.2}.

Using the gamma-matrix variation in Eq.~\eqref{C.3}, the remaining contribution is
\begin{align}
    \delta\mathcal L_D^{\mathrm{LC}}
    =
    \frac{i}{4}\big[
    \bar\psi\gamma_{(\mu}\hat D_{\nu)}\psi
    -(\hat D_{(\mu}\bar\psi)\gamma_{\nu)}\psi
    \big]\delta g^{\mu\nu}
    \,.    
\end{align}
The variation of the Dirac action is
\begin{align}
    \delta S_D
    =
    \int d^4x\,e\left[
    \delta\mathcal L_D^{\mathrm{LC}}
    -\frac12g_{\mu\nu}\mathcal L_D^{\mathrm{LC}}
    \delta g^{\mu\nu}
    \right]
    \,.   
\end{align}
Comparing this expression with the Hilbert definition
\begin{align}
    \delta S_D
    =
    -\frac{1}{2}\int d^4x\,e\,
    T_{\mu\nu}^{(D)}\delta g^{\mu\nu}
    \,,
\end{align}
we obtain
\begin{align}
    T_{\mu\nu}^{(D)}
    =
    -\frac{i}{2}
    \big[
        \bar\psi\gamma_{(\mu}\hat D_{\nu)}\psi
        -(\hat D_{(\mu}\bar\psi)\gamma_{\nu)}\psi
    \big]
    +g_{\mu\nu}\mathcal{L}_D^{\mathrm{LC}}
    \,.
\label{C.15}
\end{align}
This reproduces Eq.~\eqref{Dirac_energy_momentum_tensor}.

The interaction Lagrangian is
\begin{align}
\begin{aligned}
    \mathcal L_{\mathrm{int}}
    ={}&
    C_{\theta A}\partial_\mu\theta J_A^\mu
    +
    C_{\theta V}\partial_\mu\theta J_V^\mu
    \\
    &+C_{AA}J_{A\mu}J_A^\mu
    +C_{VV}J_{V\mu}J_V^\mu
    +C_{AV}J_{A\mu}J_V^\mu
    \,.
\end{aligned}   
\label{C.16}
\end{align}
Since the coupling functions depend only on $\theta\,$, they are unchanged under the metric variation.

The fermionic currents contain the inverse tetrad through the curved gamma matrices:
\begin{align}
    J_A^\mu
    =
    e_a{}^\mu\bar\psi\gamma^a\gamma^5\psi
    \,,\quad
    J_V^\mu
    =
    e_a{}^\mu\bar\psi\gamma^a\psi
    \,.
\end{align}
Their variations are
\begin{align}
    \delta J_A^\mu
    =
    \frac12J_{A\nu}\delta g^{\mu\nu}
    \,, \quad
    \delta J_V^\mu
    =
    \frac12J_{V\nu}\delta g^{\mu\nu}
    \,.  
\label{C.17}
\end{align}
The current-current terms in Eq.~\eqref{C.16} have no explicit metric dependence. For example,
\begin{align}
\begin{aligned}
    J_{A\mu}J_A^\mu
    &=
    g_{\mu\nu}e_a{}^\mu e_b{}^\nu
    (\bar\psi\gamma^a\gamma^5\psi)
    (\bar\psi\gamma^b\gamma^5\psi)
    \\
    &=
    \eta_{ab}
    (\bar\psi\gamma^a\gamma^5\psi)
    (\bar\psi\gamma^b\gamma^5\psi)
    \,.
\end{aligned}
\end{align}
The same result holds for $J_V^2$ and $J_A\cdot J_V\,$. 
Since the local Lorentz metric and gamma matrices are fixed, their variations vanish.

The derivative current couplings, however, depend on the inverse tetrad through $J_A^\mu$ and $J_V^\mu\,$. 
Using Eq.~\eqref{C.17}, we obtain
\begin{align}
    \delta\mathcal L_{\mathrm{int}}
    =
    \frac12
    \big[
        C_{\theta A}\partial_{(\mu}\theta J_{A\nu)}
        + C_{\theta V}\partial_{(\mu}\theta J_{V\nu)}
    \big]
    \delta g^{\mu\nu}
    \,.    
\end{align}
Including the volume-element variation and applying the Hilbert definition gives
\begin{align}
    T_{\mu\nu}^{(\mathrm{int}}
    =
    g_{\mu\nu}\mathcal L_{\mathrm{int}}
    - C_{\theta A}\partial_{(\mu}\theta J_{A\nu)}
    - C_{\theta V}\partial_{(\mu}\theta J_{V\nu)}
    \,.  
\label{C.19}
\end{align}
This is the interaction energy–momentum tensor in Eq.~\eqref{interaction_energy_momentum_tensor}. 
Together with the canonical pseudo-scalar contribution in Eq.~\eqref{scalar_energy_momentum_tensor}, Eqs.~\eqref{C.15} and \eqref{C.19} give the complete off-shell effective energy–momentum tensor.

\subsection{On-shell effective energy–momentum tensor}

The energy–momentum tensor can be simplified by using the interacting Dirac equations. Varying the effective action with respect to $\bar\psi$ gives Eq.~\eqref{Dirac_field_equation},
\begin{align}
\begin{aligned}
    0={}&
    (i\gamma^\mu\hat D_\mu-m)\psi\\
    &
    +\left[
        C_{\theta V}\partial_\mu\theta
        +2C_{VV}J_{V\mu}
        +C_{AV}J_{A\mu}
    \right]
    \gamma^\mu\psi
    \\
    &
    +\left[
        C_{\theta A}\partial_\mu\theta
        +2C_{AA}J_{A\mu}
        +C_{AV}J_{V\mu}
    \right]
    \gamma^\mu\gamma^5\psi
    \,.
\end{aligned}    
\end{align}
Multiplying this equation by $\bar\psi$ from the left gives
\begin{align}
\begin{aligned}
    i\bar\psi\gamma^\mu\hat D_\mu\psi
    &=
    m\bar\psi\psi
    -C_{\theta A}\partial_\mu\theta J_A^\mu
    -C_{\theta V}\partial_\mu\theta J_V^\mu
    \\
    & \qquad
    -2C_{AA}J_A^2
    -2C_{VV}J_V^2
    -2C_{AV}J_A \cdot J_V
    \,.
\end{aligned}
\end{align}
Similarly, variation with respect to $\psi\,$, followed by multiplication by $\psi$ from the right, gives
\begin{align}
\begin{aligned}
    -i(\hat D_\mu\bar\psi)\gamma^\mu\psi
    &=
    m\bar\psi\psi
    -C_{\theta A}\partial_\mu\theta J_A^\mu
    -C_{\theta V}\partial_\mu\theta J_V^\mu
    \\
    & \qquad
    -2C_{AA}J_A^2
    -2C_{VV}J_V^2
    -2C_{AV}J_A\cdot J_V
    \,.
\end{aligned}
\end{align}
Substituting these relations into the Dirac Lagrangian, we find
\begin{align}
\begin{aligned}
    \mathcal L_D^{\mathrm{LC}}
    ={}&
    -C_{\theta A}\partial_\mu\theta J_A^\mu
    -C_{\theta V}\partial_\mu\theta J_V^\mu
    \\
    &-2C_{AA}J_A^2
    -2C_{VV}J_V^2
    -2C_{AV}J_A\cdot J_V
    \,.
\end{aligned}
\end{align}
Consequently, the sum of the Dirac and interaction Lagrangians satisfies
\begin{align}
    \mathcal L_D^{\mathrm{LC}}
    +\mathcal L_{\mathrm{int}}
    =
    -\left(
    C_{AA}J_A^2
    +C_{VV}J_V^2
    +C_{AV}J_A\cdot J_V\right)
    \,.   
\label{C.20}
\end{align}
Combining Eqs.~\eqref{scalar_energy_momentum_tensor}, \eqref{C.15}, and \eqref{C.19}, and using Eq.~\eqref{C.20}, the full effective energy–momentum tensor becomes
\begin{align}
\begin{aligned}
    T_{\mu\nu}^{\mathrm{eff}}
    ={}&
    \partial_\mu\theta\partial_\nu\theta
    -\frac{i}{2}
    \left[
        \bar\psi\gamma_{(\mu}\hat D_{\nu)}\psi
        -(\hat D_{(\mu}\bar\psi)\gamma_{\nu)}\psi
    \right]
    \\
    &
    -C_{\theta A}\partial_{(\mu}\theta J_{A\nu)}
    -C_{\theta V}\partial_{(\mu}\theta J_{V\nu)}
    \\
    &
    -g_{\mu\nu}
    \left[
        \frac{1}{2}\partial_\rho\theta\partial^\rho\theta
        +V(\theta)
        +C_{AA}J_A^2
        +C_{VV}J_V^2
        +C_{AV}J_A\cdot J_V
    \right]
    \,.
\end{aligned}   
\label{C.21}
\end{align}

\end{appendices}

\bibliographystyle{JHEP}
\bibliography{reference}

\end{document}